\pdfoutput=1
\documentclass[10pt]{article}

\usepackage{latexml}

\usepackage[utf8]{inputenc}
\usepackage[T1]{fontenc}
\iflatexml\else
  \usepackage{preamble/styles/preprint}
\fi

\usepackage[authoryear,round]{natbib}
\setcitestyle{semicolon}

\usepackage{amsmath}
\usepackage{amsfonts}
\usepackage{booktabs}
\usepackage{nicefrac}
\usepackage{microtype}
\usepackage{xcolor}
\usepackage{graphicx}
\usepackage{url}
\usepackage{eurosym}
\DeclareUnicodeCharacter{20AC}{\euro}

\usepackage[
  colorlinks=true,
  linkcolor=blue!50!black,
  citecolor=blue!50!black,
  urlcolor=blue!50!black,
  pdftitle={Unsupervised Representation Learning for Precipitation-Driven Insurance Risk},
  pdfauthor={Rasmus V. Munkner, Torben S. Vaarby, Kare S. Jacobsen, Munir E. Hiabu, Thordis L. Thorarinsdottir},
  pdfkeywords={Self-supervised learning, Multimodal representation learning, Property insurance ratemaking, Pluvial flood risk, Aerial imagery, Generalized linear models}
]{hyperref}

\newcommand{\mE}{\mathbb{E}}

\newcommand{\mN}{\mathbb{N}}

\newcommand{\mR}{\mathbb{R}}
\newcommand{\mS}{\mathbb{S}}

\newcommand{\mV}{\mathbb{V}}

\newcommand{\cA}{\mathcal{A}}

\newcommand{\cN}{\mathcal{N}}

\newcommand{\cP}{\mathcal{P}}

\newcommand{\cU}{\mathcal{U}}

\newcommand{\cX}{\mathcal{X}}

\newcommand{\ra}{\rightarrow}

\iflatexml\else
  \usepackage{tikz}

\usetikzlibrary{positioning, fit, calc, backgrounds, calligraphy, patterns, matrix}
\usetikzlibrary{arrows, arrows.meta}
\usetikzlibrary{shapes.geometric, shapes.misc}
\usetikzlibrary{decorations.pathreplacing, decorations.markings}

\tikzstyle{arrow} = [thick, ->, >=stealth]

\fi
\title{Unsupervised Representation Learning for Precipitation-Driven Insurance Risk}

\iflatexml
\author{%
  Rasmus V. Munkner\\
  If P\&C Insurance Ltd. and University of Copenhagen\\
  \texttt{rasmus.vester.munkner@if.dk}\\
  (Corresponding author)
  \and
  Torben S. Vaarby\\
  If P\&C Insurance Ltd.\\
  \texttt{torben.strange.vaarby@if.dk}
  \and
  Kåre S. Jacobsen\\
  If P\&C Insurance Ltd.\\
  \texttt{kare.sylvest.jacobsen@if.dk}
  \and
  Munir E. Hiabu\\
  University of Copenhagen\\
  \texttt{mh@math.ku.dk}
  \and
  Thordis L. Thorarinsdottir\\
  University of Oslo\\
  \texttt{thordist@math.uio.no}
}
\else
\author{%
  Rasmus V. Munkner$^{1,2}$\footnotemark\\
  $^1$ If P\&C Insurance Ltd.\\
  $^2$ University of Copenhagen\\
  \small\texttt{rasmus.vester.munkner@if.dk} \\
  \And
  Torben S. Vaarby$^1$\\
  $^1$ If P\&C Insurance Ltd.\\
  \small\texttt{torben.strange.vaarby@if.dk} \\
  \And
  Kåre S. Jacobsen$^1$\\
  $^1$ If P\&C Insurance Ltd.\\
  \small\texttt{kare.sylvest.jacobsen@if.dk} \\
  \And
  Munir E. Hiabu$^2$\\
  $^2$ University of Copenhagen\\
  \small\texttt{mh@math.ku.dk} \\
  \And
  Thordis L. Thorarinsdottir$^3$\\
  $^3$ University of Oslo\\
  \small\texttt{thordist@math.uio.no} \\
}
\fi
\date{December 2026}

\begin{document}

\maketitle
\iflatexml\else
{%
  \renewcommand{\thefootnote}{\fnsymbol{footnote}}%
  \footnotetext[1]{Corresponding author.}%
}%
\fi

\begin{abstract}
Rainfall is a major driver of both insured and uninsured losses worldwide, with flood-related damage in Europe alone amounting to \$11 billion in 2024. These losses are expected to increase due to ongoing urbanization and the intensifying effects of climate change. In order to provide accurate risk estimates, previous research has shown that it is beneficial to include hydrological and meteorological conditions as well as unstructured data in the form of street view imagery. We extend this line of work by providing a recipe for integrating both structured and unstructured building attributes, hydrological data, meteorological data, and beyond. Our work builds upon a recent advancement in self-supervised learning and our approach requires comparatively little structured data. Our approach achieves competitive results when applied to a Danish insurance dataset.

\end{abstract}

\section{Introduction}

In recent years, weather-related damage to buildings and other infrastructure has become an increasingly pressing concern. Globally, insured losses from natural hazards were estimated at \$137 billion in 2024 with annual growth being projected at 5--7\% \citep{noauthor_sigma_2025}. A substantial share of these losses stems from precipitation-driven hazards. For instance, flooding alone caused \$11 billion in insured losses in Europe in 2024 \citep{noauthor_sigma_2025}. These figures are expected to rise due to both the increasing concentration of assets in vulnerable areas \citep{kousky_informing_2014} and the intensifying effects of climate change \citep{ipcc_climate_2023}. In this paper, we investigate data from a Danish insurance portfolio. Water-related losses in Denmark are projected to quadruple from 7 billion Danish kroner (DKK) (\euro 0.9 billion) in 2024 to 27 billion DKK (\euro 3.6 billion) by 2124 without accounting for asset densification \citep{halsnaes_okonomiske_2024}. These trends underscore the growing challenge that water-related hazards pose to society---and particularly to (re)insurers.

While catastrophic events with long return periods receive considerable attention \citep{franco_evaluation_2020}, they are not the sole drivers of losses. Several studies \citep{houston_pluvial_2011, scheel_bayesian_2013, lyubchich_can_2017, heinrich-mertsching_assessing_2023} highlight that frequent, moderate events---often resulting from ``ordinary bad weather''---can cause substantial damage, much of which is covered by standard home insurance policies. A core principle of insurance is that premiums must be sufficient to cover expected losses. Since these losses are unknown at the time of underwriting, insurers must estimate them ex ante. This ratemaking process requires differentiating between policyholders based on expected risk, thereby ensuring actuarial fairness and minimizing adverse selection \citep{meyers_enacting_2018, charpentier_insurance_2024}.

Adequate risk differentiation requires collecting features that can predict the future cost of claims. Such features are traditionally collected during the quote process and usually include basic properties such as property age and roofing material. However, these features often leave much of the variance in claims unexplained \citep{gradeci_use_2019}. This challenge is not unique to property insurance, but applies more broadly to insurance risk estimation \citep{wuthrich_isotonic_2024}. This motivates the search for more informative risk indicators.

Specifically for property insurance, a much broader set of potential risk indicators exists compared to what is commonly used in practice. These include aerial imagery, digital elevation models (DEMs), hydrological indices, and meteorological features, all of which are considered in this study. Each of these data sources represents a different modality and hence, investigations are needed to assess how the data should enter in an insurance setting. In particular, there is the question of resolution, since high-resolution geospatial data or aerial imagery does not integrate well with traditional risk models based on generalized linear models \citep{ohlsson_non-life_2010}.

We emphasize that considering each of the data sources we bring forth is not new. \citet{heinrich-mertsching_assessing_2023} consider orographic indices and meteorological data. They show that integrating these improves upon classical baselines for predicting claims frequency for a Norwegian insurance portfolio. For a Canadian street-view-imagery dataset, \citet{blier-wong_representation-learning_2024} propose to use a convolutional neural network in order to derive risk indicators. The study shows that the features derived through this process meaningfully improve the risk models targeting the frequency of water-related insurance claims.

A limitation identified by \citet{blier-wong_representation-learning_2024} is that the signal contained within insurance data is too noisy to meaningfully train a neural network to extract features from street-view imagery end-to-end. The authors address this challenge by fine-tuning a generic feature extractor pretrained on ImageNet \citep{deng_imagenet_2009} using a set of auxiliary supervised tasks related to the insured buildings based on available property tax data. The authors argue that: 

\begin{quote}
    ``Within the context of our representation learning framework, the actuarial priority lies in selecting the appropriate related tasks. One needs a good understanding of risk factors and the insured product to select relevant tasks that yield useful transferable representations.'' \citep{blier-wong_representation-learning_2024}
\end{quote}

While the argument put forward by \citet{blier-wong_representation-learning_2024} is appealing, it does not align with findings in the broader literature on pretraining of neural networks, where strong few- and zero-shot downstream performance is often observed after pretraining \citep{yosinski_how_2014, radfordLearningTransferableVisual2021, caron2021, he_masked_2022, pang2023, girdhar2023}. These findings suggest that useful downstream representations may emerge even when pretraining objectives are not explicitly designed for the target insurance application.

An additional practical limitation of the method presented by \citet{blier-wong_representation-learning_2024} is that the method is bound to imagery. Therefore, other modalities, such as patches from a high-resolution DEM or accompanying textual reports detailing building wear and tear, cannot easily be integrated with the method. With the numerous recent developments in multimodal learning \citep{radfordLearningTransferableVisual2021, bachmann2022, girdhar2023, mizrahi_2023_4m, chen2026}, it is natural to leverage these advancements for insurance applications as well.

\begin{figure}[htbp]
    \centering
    \iflatexml
        \includegraphics[width=0.95\linewidth]{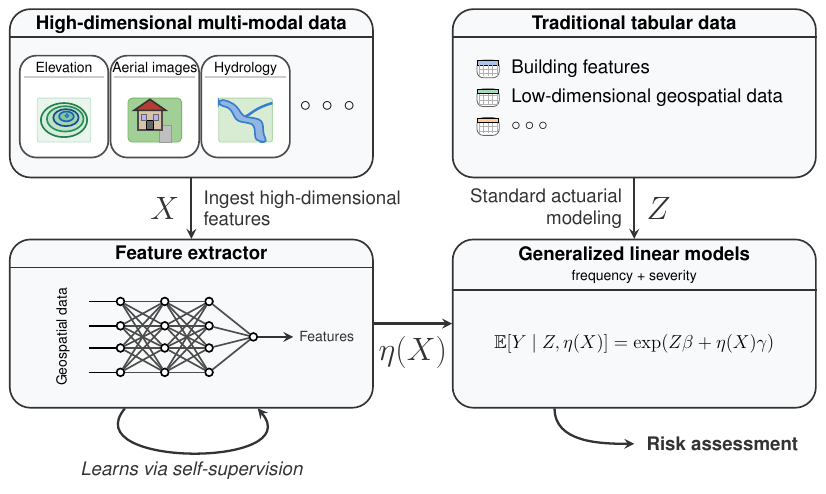}
    \else
        \begin{tikzpicture}[scale=.75, transform shape]
            \input{diagrams/framework}
        \end{tikzpicture}
    \fi
    \caption{The architecture we propose in this paper. Geospatial data are too high dimensional to be meaningfully ingested in classical insurance risk models. We therefore propose to use a feature extractor to compress the high-dimensional data into a low-dimensional representation that can be used by traditional insurance risk models.}
    \label{fig:full_pipeline}
\end{figure}

Our work addresses these challenges and opportunities in two ways.
\begin{itemize}
    \item First, we demonstrate that a feature extractor trained entirely from scratch using self-supervised learning can produce representations that provide tangible benefit for downstream insurance risk models. In doing so, we eliminate the need for both auxiliary prediction tasks introduced by \citet{blier-wong_representation-learning_2024} and pretrained models derived from ImageNet \citep{deng_imagenet_2009}.
    \item Second, we introduce a framework for learning such representations from heterogeneous high-dimensional geospatial modalities within a single model. We specifically consider aerial imagery alongside multiple high-resolution geospatial datasets and show that jointly leveraging these modalities provides a benefit beyond what is achieved through the integration of lower-resolution geospatial features similar to those considered by \citet{heinrich-mertsching_assessing_2023}.
\end{itemize}

Our approach is structurally similar to the framework of \citet{blier-wong_rethinking_2021}. An overview of the proposed pipeline is provided in Figure \ref{fig:full_pipeline}. We use a feature extractor model trained through self-supervised learning to extract features from high-dimensional geospatial data and aerial imagery. These features are subsequently used together with classical features in order to fit a classical generalized linear model for the insurance risk.

The remainder of the paper is organized as follows. Section \ref{sec:related_work} reviews related research. Section \ref{sec:data} describes the data on which we base our experiments. Section \ref{sec:methods} outlines the methodological approach. Section \ref{sec:experiments} presents the experimental details and our results. Section \ref{sec:discussion} discusses our findings, the limitations of our approach, and concludes.

\section{Related work}\label{sec:related_work}
In the following we summarize some related work.
\subsection{Property risk assessment based on hydrology}
Modeling water-related hazards has historically focused on fluvial flooding, where risk is assessed using inundation maps, damage curves, and physically-based hydraulic models \citep{smith_flood_1994, freni2010, hammond_urban_2015, steinbrich2016}. This literature has established that hydrological conditions such as water depth and local topography are important determinants of flood damage.

Subsequent work has shown that hazard intensity alone is insufficient to explain observed losses. Incorporating additional information on buildings and their local environment substantially improves predictive performance \citep{merz_review_2010, schroter_how_2014, paulikResidential2024}. These findings suggest that water-related risk is driven by both hydrological and property-specific factors, motivating the use of richer geospatial information in insurance risk assessment.

\subsection{Geospatial features in insurance risk assessment}
Unlike the post-event analyses commonly considered in hydrology, insurance applications seek to estimate future losses before hazard conditions are realized. Consequently, primary insurers typically rely on statistical models when assessing weather-related claims covered by standard property insurance policies.

A growing body of work has demonstrated that incorporating hydrological and meteorological information can improve predictions of claim frequency and severity relative to models based solely on traditional insurance variables \citep{haug_future_2011, scheel_bayesian_2013, lyubchich_can_2017, gradeci_use_2019, wahl_spatial_2022, gao2022, heinrich-mertsching_assessing_2023, moriah2026a, moriah2026}.

For example, \citet{heinrich-mertsching_assessing_2023} consider a Norwegian insurance portfolio and show that incorporating orographic and meteorological indices improves predictive performance. Similarly, \citet{moriah2026} report substantial predictive gains from combining French hydrological indicators with ERA5-derived rainfall metrics \citep{hersbach2020}; however, their key rainfall predictors rely on realized precipitation and are therefore not directly available for risk assessment at the time of underwriting.

While effective, these approaches typically rely on manually constructed geospatial features. Such feature engineering is time-consuming and requires substantial domain expertise \citep{bengio_representation_2014, lecun2015, blier-wong_rethinking_2021}. Moreover, the information available to the predictive model is constrained by the set of features selected during this process. This motivates the investigation of representation learning approaches that can directly exploit richer geospatial data sources while reducing the need for manual feature construction. Such approaches also make it possible to leverage high-resolution and spatially localized data that are difficult to incorporate into traditional actuarial modeling pipelines.

\subsection{Representation learning in insurance}
Generalized linear models \citep{nelder_generalized_1972} have long been the dominant paradigm for insurance risk assessment \citep{ohlsson_non-life_2010}. More recently, a growing body of work has investigated methods originating from machine learning, including tree-based methods, neural networks, and hybrid approaches \citep{wuthrich_editorial_2019, noll_case_2020, blier-wong_rethinking_2021, delong_use_2023, richman_localglmnet_2023, wuthrich_2023_statistical, brauer2024a, padayachy2026}; see also \citet{blier-wong2021a} and \citet{embrechts2022} for broader reviews. Much of this literature focuses on extracting more predictive value from existing actuarial features while reducing the need for time-consuming manual feature engineering.

Representation learning further expands the range of data sources that can be incorporated into insurance models. For example, representation learning approaches have been used to process high-dimensional telematics data \citep{gao_convolutional_2019, gao_claims_2019, hannon_statistical_2025}, textual data \citep{lee_2020_actuarial}, spatial census data \citep{blier-wong_geographic_2022}, and street-view imagery \citep{blier-wong_representation-learning_2024}.

A persistent challenge for such approaches is that insurance outcomes are typically too sparse to directly supervise the learning of rich representations \citep{blier-wong_rethinking_2021, blier-wong_representation-learning_2024}. Consequently, existing methods often rely on external supervision through manual feature engineering, auxiliary prediction tasks, pretrained models, or combinations thereof. Similar challenges have driven a broader shift in the machine learning literature from supervised pretraining towards self-supervised learning, where representations are learned directly from unlabeled data \citep{devlin_bert_2019, radfordLearningTransferableVisual2021, caron2021, he_masked_2022}.

\subsection{Self-supervised pretraining}
Self-supervised learning (SSL) refers to methods that learn representations from large collections of unlabeled data by constructing prediction tasks from the data itself. By avoiding the need for manually annotated labels, such methods can leverage substantially larger datasets than would otherwise be feasible and have become a dominant paradigm for pretraining foundation models. Successful applications have been demonstrated in language \citep{devlin_bert_2019, brown2020}, computer vision \citep{caron2021, he_masked_2022}, and multimodal learning \citep{radfordLearningTransferableVisual2021, girdhar2023, mizrahi_2023_4m}.

Existing SSL approaches can broadly be divided into reconstruction-based \citep{vincent2008, devlin_bert_2019, he_masked_2022, mizrahi_2023_4m} and joint-embedding approaches \citep{bardes2021, assran_self-supervised_2023, balestriero_lejepa_2025, chen2026}. Reconstruction methods learn by predicting missing information from an input sample. While such objectives naturally avoid representational collapse, they also incentivize the modeling of low-level details that may be irrelevant for downstream tasks.

Joint-embedding methods instead learn representations by bringing multiple views of the same sample into agreement in a shared latent space. This shifts the learning objective towards higher-level semantic structure, but introduces the risk of representational collapse, where all inputs are mapped to identical embeddings. Addressing this challenge has been a major focus of recent SSL research. Earlier approaches prevented collapse via explicit negative samples \citep{chen_2020_simple} or asymmetric architectural mechanisms \citep{grill_2020_bootstrap}, whereas a growing body of work has demonstrated that collapse can be avoided effectively through suitably designed latent-space objectives and regularization strategies alone \citep{zbontar_2021_barlow, bardes2021, balestriero_lejepa_2025}. Recent theoretical work further suggests that, under suitable assumptions, such methods may recover aspects of the underlying data-generating process \citep{klindt2026}.

\section{Data}\label{sec:data}
\begin{figure}[htbp]
    \centering
    \includegraphics[width=\linewidth]{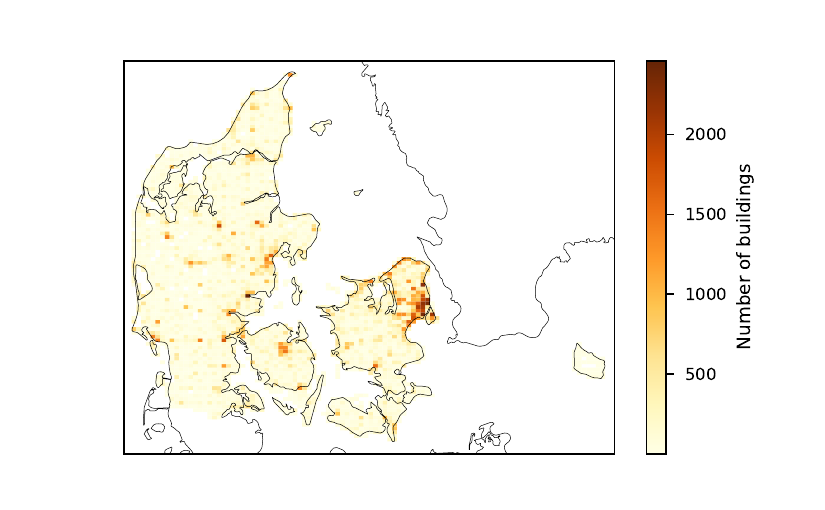}
    \caption{Geographical distribution of buildings included in the insurance application for this study. A large number of buildings are located in the capital region in the eastern part of the country, yet the portfolio covers the entire country.}
    \label{fig:spatial_distribution}
\end{figure}

The insurance application we consider in this paper rests upon a dataset provided by If P\&C Insurance Ltd. This dataset describes a Danish insurance portfolio observed from 2018 through 2024. The portfolio contains 394,441 unique buildings. Buildings are not necessarily insured by If for the full period, resulting in 1,547,393 insured building-years included in the dataset. All insured buildings are located in Denmark and the geographical distribution of buildings is shown in Figure \ref{fig:spatial_distribution}.

\begin{figure}[htbp]
    \centering
    \includegraphics[width=\linewidth]{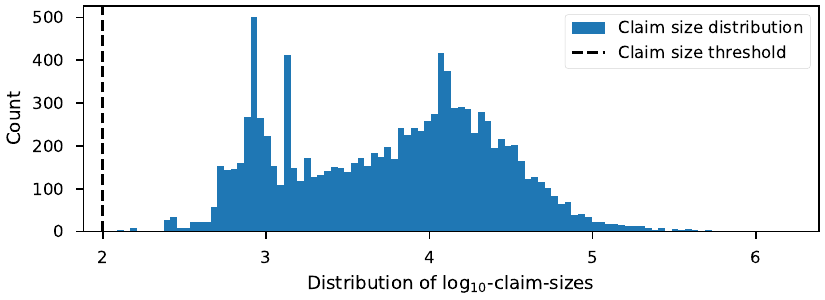}
    \caption{Histogram of $\log_{10}(\texttt{Claim size})$. The claims are not all following a single unimodal distribution, potentially due to different sources of the damage, but potentially also due to different buildings exhibiting different severity distributions. Claims smaller than the claim size threshold of 100 DKK (\euro 13) were excluded from the analysis.}
    \label{fig:claimsize_hist}
\end{figure}

The dataset contains 11,097 insurance claims exceeding 100 DKK (\euro 13) resulting from water-related perils. These are predominantly precipitation-driven water intrusion events, most often arising from rainwater entering buildings through roofs or other building-envelope vulnerabilities. All monetary amounts (including the 100 DKK threshold) are measured in 2010-DKK, i.e.\ claim amounts are discounted with an appropriate index. The average claims frequency is 0.0072 claims per year and the average claim severity is 15,745 DKK (\euro 2,099), yielding an average risk premium of 113 DKK (\euro 15) per year. A histogram of the logged claim amounts is shown in Figure \ref{fig:claimsize_hist}.

In order to model individual frequency and severity distributions for buildings in Denmark, we consider a number of building features which are listed in the Danish Building Registry (BBR). Specifically, we consider building type, construction year, building footprint area, wall material, roof material, basement presence, bathroom count, residential zone, and purchase price.

In addition to the building features, each building is associated with a geographical geometry polygon, which acts as a link between the building, geographical features near the building, and aerial imagery displaying the building. Specifically, we have collected terrain elevation, Height Above the Nearest Drainage (HAND) index \citep{nobre_height_2011}, average daily precipitation, average daily temperature, soil saturation, and phreatic depth at a coarse scale. These modalities are only available at a coarse scale and hence each of them can be summarized by a single number per building we consider. They can therefore enter into traditional risk models with no special preprocessing.

Additionally, we used georeferencing to collect orthographic photos, oblique photos, bluespot index, and surface elevation above terrain. Each of these modalities is available at a finer scale and hence each building is associated with one or more tensors of values per modality. This means that these modalities cannot enter traditional risk models for our insurance data due to their dimensionality. Some form of dimensionality reduction and interpretation of the raw modalities is needed to access the risk-relevant information found in each one. This is the major challenge we aim to solve in this paper, and we present our methodology for doing so in Section \ref{sec:methods}.

All data, except the insurance records provided by If P\&C Insurance Ltd., are freely available from the relevant data providers. We provide additional information on each data source in Appendix \ref{appendix:datasets}, including links to the websites of the data providers.

\section{Methods}\label{sec:methods}

In this section, we motivate and present our framework for integrating heterogeneous high-dimensional geospatial data into classical insurance risk models. Our starting point is a classical insurance setup:
We have observed a portfolio of $N$ buildings with information
$(Z_n,X_n,w_n, (Y_{n,k})_{k=1,\dots, \infty})$, $n=1,\dots,N$,
where  $Z_n \in \mR^p$ are classical tabular features,
the entry $X_n\in \mathcal X$ describes a collection of unstructured data like aerial images and nearby orography and $w_n>0$ is the number of years the building has been observed in the portfolio.
Lastly, the series $(Y_{n,k})_{k=1,\dots, \infty}$ are claim sizes
and $C_n=\sum_{k=1}^\infty 1(Y_{n,k}>0)$ is the number of non-zero claims.

For the underlying data-generating process, we assume that the claim counts are governed by a set of mutually independent Poisson processes, i.e.\ $C_n \sim \operatorname{Poisson}(w_nf(Z_n, X_n))$ where $f: \mR^p \times \cX \rightarrow (0,\infty)$ is an unknown frequency function such that $f(z,x)$ corresponds to the expected number of claims per year for a building with features $(z,x) \in \mR^p \times \cX$.

Additionally, we model claims as marks associated with each Poisson process and we assume these are independent of one another and of each counting process. We assume that the $k$th claim associated with the $n$th building is a random variable $Y_{n,k} \sim \operatorname{Gamma}(s(Z_n,X_n), \psi s(Z_n,X_n)^2)$, where we use the mean-variance parametrization for the gamma distribution and $s: \mR^p \times \cX \rightarrow (0,\infty)$ is a function such that a building with features $(z,x)$ should expect an average claim severity of $s(z,x)$. The parameter $\psi$ is a nuisance dispersion parameter, which we will not deal with explicitly.

In the above setting, an insurance risk model consists of a pair of estimates $(\hat{f}, \hat{s})$ for the frequency and severity components of the system. Standard actuarial practice is to model these as generalized linear models in the $Z_n$-features with a logarithmic link function, i.e.
\begin{equation}\label{eq:glm}
    \hat{f}(z,x) = \exp(z^T\hat{\beta}), \quad
    \hat{s}(z,x) = \exp(z^T\hat{\gamma}),
\end{equation}
where we may optionally assume that $z \in \mR^p$ contains a constant (intercept) without loss of generality. One critique of this model is that it does not take advantage of the unstructured features $X_n$ associated with each building. Yet this model is extremely transparent and well known to the insurance industry. Hence, we are interested in integrating the information available in the unstructured features while preserving the model structure as much as possible.

One proposal on how to achieve this comes from \citet{blier-wong_rethinking_2021}. In this work, the authors argue for a two step procedure. First, we learn a mapping $\eta: \cX \ra \mR^q$ which transforms our unstructured data into a manageable Euclidean space. We call this pretraining. Secondly, we concatenate these to the usual selection of tabular features, i.e.\ we consider $\Tilde{Z}_n = (Z_n, \eta(X_n)) \in \mR^{p+q}$ and base our generalized linear models on this set of features instead of $Z_n \in \mR^p$. This approach was further demonstrated by \citet{blier-wong_representation-learning_2024}, where the authors applied it with $X_n$ representing a street-view image of the $n$th house in the portfolio they considered.

While these past works clearly show the efficacy of the method, they face two limitations. First, their method for obtaining the feature extractor $\eta$ relies on fine-tuning a pretrained model on a set of insurance-related tasks. It is argued that the selection of these tasks is essential for $\eta$ to learn useful characteristics from the unstructured data. We question this claim by considering an alternative in the form of a self-supervised training objective introduced by \citet{balestriero_lejepa_2025}. Using a self-supervised objective instead of the hand-picked auxiliary tasks is both simpler and more general, since it works even when no auxiliary tasks are available. We provide the details on this in Section \ref{sec:methods_ssl}.

Second, the application of the representation learning framework demonstrated by \citet{blier-wong_representation-learning_2024} only considers street view imagery rather than multimodal unstructured data. Hence, it is not clear from these past works how to extend the framework when multiple modalities are present. We resolve this gap by presenting a concrete proposal inspired by \citet{dosovitskiy_image_2020} for how to integrate multiple modalities with a modern deep learning architecture. We provide the details on this in Section \ref{sec:methods_model}.

\subsection{Choice of self-supervised pretraining objective}\label{sec:methods_ssl}
The aim of this section is to introduce the self-supervised objective (LeJEPA) introduced by \citet{balestriero_lejepa_2025} that we propose to use for learning a feature extractor $\eta: \cX \ra \mR^q$. For this purpose, we consider $\eta = \eta_\omega$ with $\omega \in \Omega \subseteq \mR^r$ representing a set of parameters governing the behavior of $\eta_\omega$ such that $\omega \mapsto \eta_\omega(x)$ is differentiable and can enter into a stochastic gradient descent scheme.

To define the objective we wish to work with in such a scheme, we consider an arbitrary probability space $(\cU, \cA_{\cU}, P^U)$ and a family of functionals $(\nu_u[\cdot])_{u \in \cU}$ such that $\nu_u[\eta]: \cX \ra \mR^q$ represents a modified version of the original feature extractor. E.g.\ $\nu_u[\eta]$ may disregard certain modalities, augment the input or otherwise modify the calculations performed by $\eta$, e.g.\ applying stochastic dropout \citep{srivastava_2014_dropout}. The interpretation of each of the augmentations $\nu_u[\eta]$ is that it does not change the parametrization of the feature extractor, but it changes how it operates in some predefined way. We provide more details on our choice of augmentations in Section \ref{sec:methods_augmentation}.

We will make the assumption that each such augmentation is somehow insubstantial in the sense that we want $\nu_u[\eta] \approx \nu_w[\eta]$ for all $u,w \in \cU$. For example, if the $u$-view forces the feature extractor to operate on a northward view of a building $X_n$ and the $w$-view forces the feature extractor to operate on a southward view of the building $X_n$, the resulting extracted features should be similar because both sets originated from the same building. Formally, we define the invariance loss based on $\nu, P^U$ as the quantity
\begin{align*}
    L_{\text{Inv}}(\eta) = \mE[\text{tr}(\mV[\nu_U[\eta](X_n) \mid X_n])],
\end{align*}
where $\text{tr}: \mR^{q \times q} \ra \mR$ represents the trace and $\mV[\nu_U[\eta](X_n) \mid X_n]$ is the conditional covariance matrix of $\nu_U[\eta](X_n) \in \mR^q$.

Minimizing the invariance loss teaches the feature extractor $\eta_\omega$ to be invariant to the perturbations defined by $(\nu_u)_{u \in \cU}$. Given that these perturbations align with uninformative aspects of the features, this implicitly teaches the feature extractor to perform feature selection, see also \citet{klindt2026}.

The catch for this objective is that if $\eta$ is constant then typically so is $u \mapsto \nu_u[\eta]$ and it will perfectly minimize the invariance loss while not providing any relevant information about the input features. This problem is known as feature collapse. To prevent it, it is useful to require a certain regularity on $\nu_U[\eta](X_n)$ over the joint distribution of $(U,X_n)$. The proposal of \citet{balestriero_lejepa_2025} is to require that $\nu_U[\eta](X_n) \sim \cN_q(0,I_q)$, which is motivated through a minimal worst-case risk argument. In order to enforce this in a practical pretraining setting, we make use of the Cram\'er--Wold device, namely that
\begin{equation}\label{eq:cramer_wold}
    Y \sim \cN_q(0,I_q) \Leftrightarrow \forall a \in \mS^{q-1}: a^TY \sim \cN(0,1).
\end{equation}

The implication of Equation \ref{eq:cramer_wold} is that multivariate isotropic Gaussianity is equivalent to each projection along a direction $a \in \mS^{q-1}$ following a standard Gaussian distribution. This is advantageous, because a wealth of univariate tests for normality are available and such a test can be used to construct a regularization objective.

Namely, let $T: \cP(\mR) \ra [0,\infty)$ denote a test statistic operating on the space of probability measures over $\mR$ such that $T(P)$ is large whenever $P$ is different from $\cN(0,1)$. Abusing the notation $T(Z) = T(P^Z)$, where $P^Z$ denotes the distribution of the random variable $Z$, we may use this to construct a loss function
\begin{equation}\label{eq:sigreg}
    L_{\text{SIGReg}}(\eta) = \frac{1}{\lvert A\rvert}\sum_{a \in A}T(a^T\nu_U[\eta](X_n)), \quad A \subseteq \mS^{q-1}.
\end{equation}

By virtue of the test statistic's definition and Equation \ref{eq:cramer_wold}, minimizing this loss will drive the distribution of the perturbed and extracted features towards an isotropic Gaussian distribution, thus preventing feature collapse.

For the concrete choice of test statistic, it is proposed by \citet{balestriero_lejepa_2025} that the Epps-Pulley test is used \citep{eppsTestNormalityBased1983}. That is, we use
\begin{equation}\label{eq:epps_pulley}
    T(Z) = \int \lvert\phi_Z(t) - \phi_{\cN(0,1)}(t)\rvert^2 w(t)\,dt, \quad \phi_Z(t) = \mE[e^{itZ}], \quad w(t) = e^{-\frac{t^2}{2}}.
\end{equation}
Concretely for mini-batch stochastic gradient descent, we use a weighted sum of the invariance and SIGReg losses as our target, namely
\begin{equation}\label{eq:lejepa_loss}
    L(\eta) = (1-\lambda)L_{\text{Inv}}(\eta) + \lambda L_{\text{SIGReg}}(\eta).
\end{equation}
Here $\lambda \in (0,1)$ is a hyperparameter that is chosen experimentally.

\subsection{Choice of model architecture}\label{sec:methods_model}
For this section, our goal is to provide a motivation for our choice of feature extractor $\omega \mapsto \eta_\omega$. For this, we wish to use a modern deep learning architecture for reasons of expressiveness and efficiency. Most modern architectures \citep{vaswani_attention_2017, dosovitskiy_image_2020, jaegle_perceiver_2021} are built to operate on sequences of embedding vectors represented as elements in $\mR^{\ast \times d} := \bigcup_{L=1}^\infty \mR^{L \times d}$, some matrix with $d$ columns and some finite number of rows.
Here $d \in \mN$ represents the embedding dimension and is typically chosen experimentally.

In order to be able to use such a modern deep learning architecture $\kappa: \mR^{\ast \times d} \ra \mR^q$, we first need to translate our multimodal samples $X_n \in \cX$ into $\mR^{\ast \times d}$. For this, we use a preprocessing model $\rho: \cX \ra \mR^{\ast \times d}$, which allows us to compose $\eta = \kappa \circ \rho$. While off-the-shelf architectures exist for $\kappa$, no standardized construction exists for $\rho$, since it is fundamentally $\cX$-dependent. We therefore provide a suitable architecture for $\rho$ below in the spirit of \citet{dosovitskiy_image_2020}.

The idea is to cut each modal sample into small blocks, called patches, flatten
each patch into a vector, project it together with its position into
$\mathbb{R}^d$, and concatenate the resulting embeddings across modalities.
We now make this precise.

Each sample consists of $M$ modal samples, $X_n = (X_{n,1}, \dots, X_{n,M})$, where
\[
  X_{n,m} \in \mathbb{R}^{S^1_{n,m} \times \cdots \times S^{k_m}_{n,m}},
\]
$k_m \in \mathbb{N}$ is the number of axes of modality $m$, and
$S_{n,m} = (S^1_{n,m}, \dots, S^{k_m}_{n,m}) \in \mathbb{N}^{k_m}$ is its shape. Accordingly, $\mathcal{X} = \prod_{m=1}^{M} \bigcup_{S \in \mathbb{N}^{k_m}} \mathbb{R}^{S^1 \times \cdots \times S^{k_m}}$,
equipped with its Borel $\sigma$-algebra.
For each $m \in [M] := \{1, \dots, M\}$ we choose a patch size
$Q_m = (Q^1_m, \dots, Q^{k_m}_m) \in \mathbb{N}^{k_m}$ such that
\begin{equation}\label{eq:patch_size}
  A^k_{n,m} := \frac{S^k_{n,m}}{Q^k_m} \in \mathbb{N}
  \qquad \text{for all } n \in [N],\ k \in [k_m].
\end{equation}
Such a choice is always possible, since $Q^k_m = 1$ satisfies \eqref{eq:patch_size},
although more efficient choices may exist in practice.
Condition \eqref{eq:patch_size} means that axis $k$ of $X_{n,m}$ splits into
$A^k_{n,m}$ consecutive blocks of length $Q^k_m$.
For a position
\[
  \theta = (\theta_1, \dots, \theta_{k_m}) \in \Theta_{n,m}
  := [A^1_{n,m}] \times \cdots \times [A^{k_m}_{n,m}],
\]
the patch of $X_{n,m}$ at $\theta$ is the sub-array
\[
  X^{(\theta)}_{n,m}
  := \bigl( X_{n,m}[i_1, \dots, i_{k_m}] \bigr)_{
       i_k \in \{(\theta_k - 1) Q^k_m + 1, \, \dots, \, \theta_k Q^k_m\},\ k \in [k_m]}
  \in \mathbb{R}^{Q^1_m \times \cdots \times Q^{k_m}_m}.
\]
The patches do not overlap and together cover $X_{n,m}$. There are
\[
  A_{n,m} := |\Theta_{n,m}| = \prod_{k=1}^{k_m} A^k_{n,m}
\]
of them, each with $B_m := \prod_{k=1}^{k_m} Q^k_m$ entries.
We enumerate the positions in lexicographic order as
$\theta_{n,m,1}, \dots, \theta_{n,m,A_{n,m}}$ and denote the flattened patches by
\[
  X_{n,m,j} := \operatorname{vec}\bigl( X^{(\theta_{n,m,j})}_{n,m} \bigr) \in \mathbb{R}^{B_m},
  \qquad j \in [A_{n,m}],
\]
where $\operatorname{vec}$ stacks the entries of an array in a fixed order.
See Figure~\ref{fig:patchify} for an illustration.

\iflatexml
\begin{figure}[htbp]
\centering
\includegraphics[width=0.55\linewidth]{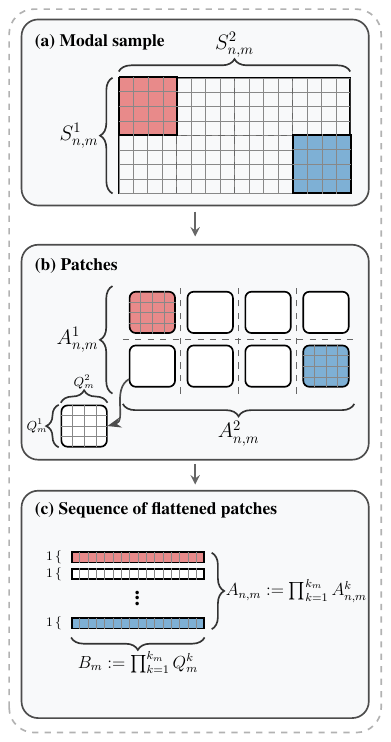}
\caption{Illustration of the patchification approach. \textbf{(a)} Shows a raw modal sample of shape $S_{n,m} = (8,16)$. \textbf{(b)} Shows the same modal samples cropped into patches, each of shape $Q_m = (4,4)$. The number of patches along the row dimension is $A_{n,m}^1 = 2$ and the number of patches along the column dimension is $A_{n,m}^2 = 4$. \textbf{(c)} Shows the individual patches in sequence. Each patch is flattened into a vector, hence we have $A_{n,m} = \prod_{k=1}^{k_m} A_{n,m}^k = 8$ vectors, each of length $B_m = \prod_{k=1}^{k_m} Q_m^k = 16$.}
\label{fig:patchify}
\end{figure}
\begin{figure}[htbp]
\centering
\includegraphics[width=0.5\linewidth]{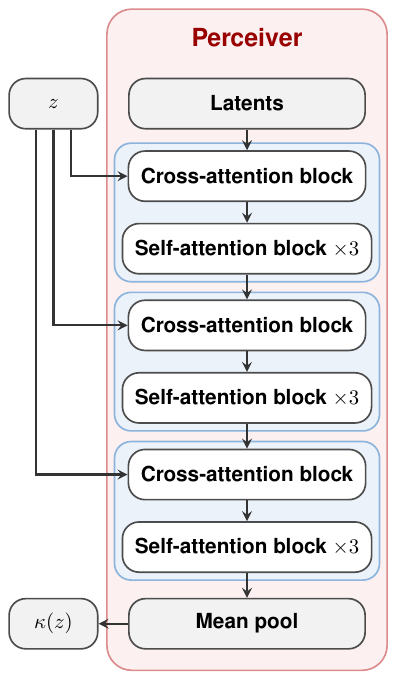}
\caption{For our experiments, we use a Perceiver-type architecture with $32$ latents of dimension $d=384$, and three major sections comprised of an initial cross-attention block followed by three self-attention blocks. Each cross-attention and self-attention block contains a 6-headed attention layer operating on DyT-normalized \citep{zhu_transformers_2025} latents (and inputs in the case of cross-attention). The results are added to the original latents, which are then normalized via another DyT operation and fed into an MLP with a single hidden layer of dimension $1536$ and GELU \citep{hendrycks_gaussian_2023} activation. The MLP results are added to the latents, which are then passed to the next block until the latents are finally mean-pooled into a single output vector.}
\label{fig:trunk}
\end{figure}
\else
\begin{figure}[htbp]
\centering
\begin{minipage}[t]{0.48\textwidth}
\centering
\begin{tikzpicture}[scale=0.7, transform shape]
\input{diagrams/patchify_vertical}
\end{tikzpicture}
\caption{\textbf{(Left)} Illustration of the patchification approach. \textbf{(a)} Shows a raw modal sample of shape $S_{n,m} = (8,16)$. \textbf{(b)} Shows the same modal samples cropped into patches, each of shape $Q_m = (4,4)$. The number of patches along the row dimension is $A_{n,m}^1 = 2$ and the number of patches along the column dimension is $A_{n,m}^2 = 4$. \textbf{(c)} Shows the individual patches in sequence. Each patch is flattened into a vector, hence we have $A_{n,m} = \prod_{k=1}^{k_m} A_{n,m}^k = 8$ vectors, each of length $B_m = \prod_{k=1}^{k_m} Q_m^k = 16$.}
\label{fig:patchify}
\end{minipage}
\hfill
\begin{minipage}[t]{0.48\textwidth}
\centering
\begin{tikzpicture}
\input{diagrams/trunk_vertical}
\end{tikzpicture}
\caption{\textbf{(Right)} For our experiments, we use a Perceiver-type architecture with $32$ latents of dimension $d=384$, and three major sections comprised of an initial cross-attention block followed by three self-attention blocks. Each cross-attention and self-attention block contains a 6-headed attention layer operating on DyT-normalized \citep{zhu_transformers_2025} latents (and inputs in the case of cross-attention). The results are added to the original latents, which are then normalized via another DyT operation and fed into an MLP with a single hidden layer of dimension $1536$ and GELU \citep{hendrycks_gaussian_2023} activation. The MLP results are added to the latents, which are then passed to the next block until the latents are finally mean-pooled into a single output vector.}
\label{fig:trunk}
\end{minipage}
\end{figure}
\fi
We define the normalized position coordinates for $j \in [A_{n,m}]$ as
\begin{equation}\label{eq:patch_position}
    \Tilde{\theta}_{n,m,j} = \left(\frac{2\theta_{n,m,j,1} - 1}{A_{n,m}^1} - 1, \ldots, \frac{2\theta_{n,m,j,k_m} - 1}{A_{n,m}^{k_m}} - 1\right) \in (-1,1)^{k_m}.
\end{equation}

Letting $\text{pr}_{m}: \mR^{B_m + k_m} \ra \mR^d$ denote a set of learnable linear projections, we define $\rho: \cX \ra \mR^{\ast \times d}$ as
\begin{equation}\label{eq:preproc}
\iflatexml
\rho(X_n) = \bigl(\text{pr}_{1}(X_{n,1,1}, \Tilde{\theta}_{n,1,1}), \ldots, \text{pr}_{1}(X_{n,1,A_{n,1}}, \Tilde{\theta}_{n,1,A_{n,1}}), \ldots, \text{pr}_{M}(X_{n,M,1}, \Tilde{\theta}_{n,M,1}), \ldots, \text{pr}_{M}(X_{n,M,A_{n,M}}, \Tilde{\theta}_{n,M,A_{n,M}})\bigr).
\else
\begin{split} 
\rho(X_n) = \big( &\text{pr}_{1}(X_{n,1,1}, \Tilde{\theta}_{n,1,1}), \ldots, \text{pr}_{1}(X_{n,1,A_{n,1}}, \Tilde{\theta}_{n,1,A_{n,1}}), \ldots,\\ &\text{pr}_{M}(X_{n,M,1}, \Tilde{\theta}_{n,M,1}), \ldots, \text{pr}_{M}(X_{n,M,A_{n,M}}, \Tilde{\theta}_{n,M,A_{n,M}}) \big).
\end{split}
\fi
\end{equation}
Note that this construction implies that the length of the resulting embedding sequence becomes $L_n = \sum_{m=1}^M A_{n,m}$, which may be different between samples if they are not similarly shaped.
In our experiments later all samples of a modality have the same shape with $L_n = 400$ for all $n$.

For the choice of $\kappa: \mR^{\ast \times d} \ra \mR^q$, we have considered two options---the Transformer-Decoder \citep{dosovitskiy_image_2020} and the Perceiver \citep{jaegle_perceiver_2021}. Either is able to run effectively on modern hardware and has demonstrated good performance for other problems. In the end, we decided to use the Perceiver architecture, because it remains computationally efficient when processing longer sequences, which significantly lessened computational requirements for doing inference with unmasked samples. The architecture is shown in Figure \ref{fig:trunk}.

\subsection{Augmentation functionals}\label{sec:methods_augmentation}
For this section, we outline our choice of augmentation functionals $(\nu_u)_{u \in \cU}$. Apart from being a key component of the self-supervised learning procedure defined in Section \ref{sec:methods_ssl}, the use of augmentations is also extremely common in most modern applications of deep learning \citep{krizhevsky_2012_imagenet, yun_2019_cutmix, cubuk_2020_randaugment, assran_2022_masked} because they reduce overfitting by artificially expanding the data.

Augmentations typically come in two forms. They are either tailored to the target domain, e.g.\ operations on color in computer vision \citep{krizhevsky_2012_imagenet, tian_2020_contrastive}, or they are based on masking \citep{devlin_bert_2019, he_masked_2022, mizrahi_2023_4m}. Here, we pursue a masking-based approach, because it generalizes cleanly across modalities, reduces computational requirements during training \citep{he_masked_2022}, has an appealing interpretation \citep{covert_2021_explaining}, and can be applied easily to the sequence-of-embedding representations. That is, we let $\nu_u[\eta](X_n) = \kappa \circ m_u \circ \rho(X_n)$, where $m_u: \mR^{\ast \times d} \ra \mR^{\ast \times d}$ is some masking function dropping elements within the sequence $\rho(X_n)$.

\begin{figure}[htbp]
    \centering
    \iflatexml
        \includegraphics[width=0.95\linewidth]{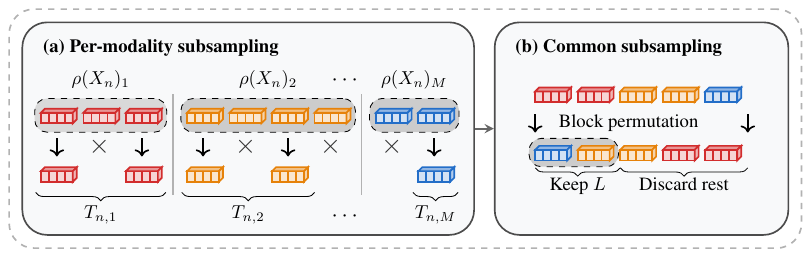}
    \else
        \begin{tikzpicture}[scale=0.9, transform shape]
            \input{diagrams/subsampling_horizontal}
        \end{tikzpicture}
    \fi
    \caption{Illustration of the sub-sampling process. \textbf{(a)} Each set of embedding sequences corresponding to a modality is initially subsampled to $T_{n,m}$ embedding vectors. \textbf{(b)} We subsample the resulting embedding sequences via thinned block permutation to end up with a total of $L$ embedding vectors.}
\label{fig:subsample}
\end{figure}

In order to describe a general family of masking strategies, we split masking into two steps $m_u = m_{2,u} \circ m_{1,u}$. Our approach is shown in Figure \ref{fig:subsample}. The first step operates independently per modality and chooses a random fraction $t_{n,m} \in (\text{low}_m,\text{high}_m)$, and keeps $T_{n,m} = \lceil t_{n,m}A_{n,m} \rceil$ embedding vectors from said modality in the spirit of \citet{dong_2025_understanding}. The minimal and maximal fractions $(\text{low}_m,\text{high}_m)$ are chosen as experiment hyperparameters. For the second step, we consider the resulting sequence of blocks of embedding vectors
\begin{align}\label{eq:sequence_of_embeddings}
    m_{1,u}(\rho(X_n)) := \left(\underbrace{\left[\rho(X_n)_{1}^{(1)}, \ldots, \rho(X_n)_{1}^{(T_{n,1})}\right]}_{\text{Modality }1}, \ldots, \underbrace{\left[\rho(X_n)_{M}^{(1)}, \ldots, \rho(X_n)_{M}^{(T_{n,M})}\right]}_{\text{Modality }M}\right).
\end{align}
Enumerating the individual embedding vectors as $(\rho(X_n)^{(1)}, \ldots, \rho(X_n)^{(T_n)})$ with $T_n = \sum_{m=1}^M T_{n,m}$, we let
\begin{align*}
    I_k = \begin{cases}
        1 & \rho(X_n)^{(k)} \text{ and } \rho(X_n)^{(k+1)} \text{ belong to the same modality}, \\
        0 & \text{otherwise}.
    \end{cases}
\end{align*}
The sequence $(I_k)_{k \in [T_n-1]}$ defines blocks of the sequence $m_{1,u}(\rho(X_n))$ through consecutive regions of ones. We now let $(J_k)_{k \in [T_n - 1]}$ be a collection of i.i.d.\ random variables with $J_k \sim \text{Bern}(p_{\text{cohesion}})$ with $p_{\text{cohesion}} \in [0,1]$ an experimentally chosen hyperparameter. This lets us define $I_k' = I_kJ_k \in \{0,1\}$, which similarly to $(I_k)_{k \in [T_n-1]}$ defines a partition of $m_{1,u}(\rho(X_n))$ through consecutive regions of ones. Note that $p_{\text{cohesion}} = 0$ implies that each block contains only a single embedding vector, whereas $p_{\text{cohesion}} = 1$ implies that blocks correspond exactly to modalities.

In order to perform the second round of masking, we randomly permute the order of blocks defined by $(I_k')_{k \in [T_n-1]}$ and keep only the first $L_n \in \mN$ embedding vectors from the permuted sequence. Depending on the choice of $p_{\text{cohesion}}$, the resulting sequence will either contain a random mix of embedding vectors across modalities, or it will predominantly feature many embedding vectors from a few modalities. Note that the final sequence length $L_n \in \mN$ is sampled and the minimum and maximum values are experimentally chosen hyperparameters. In practice, we will enforce $L_n = L$ for all $n \in [N]$, because many implementations of deep learning models expect fixed-length sequences inside each batch, and forcing sequence lengths to be equal via masking allows us to take advantage of standard implementations.

\section{Experiments}\label{sec:experiments}
In this section, we apply the framework developed in Section \ref{sec:methods} to the dataset described in Section \ref{sec:data}. The first step towards this is conducting pretraining in order to obtain a set of features representing the high-dimensional geospatial data and aerial imagery. This is done in Section \ref{sec:experiment_ssl}. Following this, we fit models for the frequency component in Section \ref{sec:experiment_freq} and models for the severity component in Section \ref{sec:experiment_sevr}.

\begin{figure}[htbp]
    \centering
    \includegraphics[width=\linewidth]{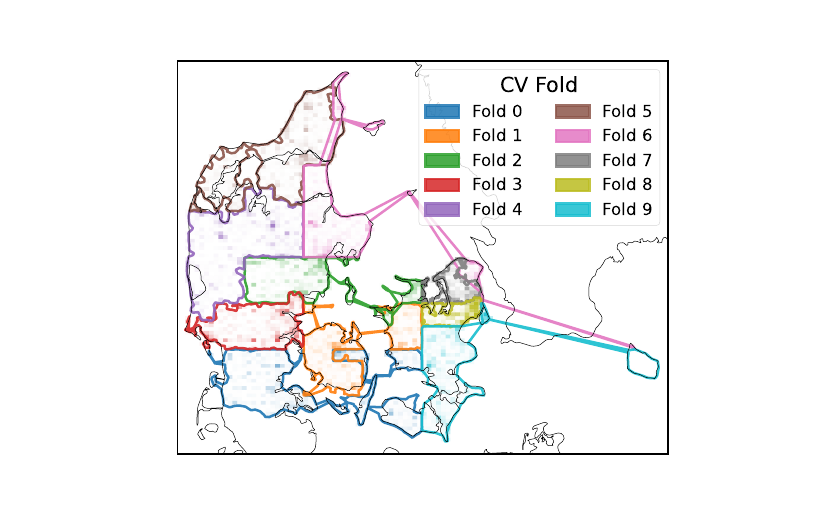}
    \vspace{-40pt}
    \caption{Partition of buildings into 10 spatially contiguous folds.}
    \label{fig:cv_spatial}
\end{figure}

The basis for all experiments is a 10-fold split of the buildings in the If P\&C Insurance Ltd.\ portfolio. In order to minimize spatial leakage, we construct the folds by mapping each building's centroid coordinates to a point in the unit interval via a 2-dimensional space-filling Hilbert curve \citep{hilbert_1891_ueber, altay_2021_hilbertcurve}. The folds then correspond to a 10-fold partitioning of the unit interval into sub-intervals with the same number of buildings in each. The resulting spatial partition is shown in Figure \ref{fig:cv_spatial}.

\subsection{Pretraining}\label{sec:experiment_ssl}
Our goal for this section is to train a model with the architecture laid out in Section \ref{sec:methods_model}. Our aim is to compare the self-supervised methodology laid out in Section \ref{sec:methods_ssl} with transfer learning based on auxiliary tasks as proposed by \citet{blier-wong_representation-learning_2024}. In addition, we wish to check the claim made by \citet{blier-wong_representation-learning_2024} that it is not feasible to learn a feature extractor directly from insurance data.

We therefore set up three identical models following Section \ref{sec:methods_model}. The parameters for the preprocessing step are provided in Table \ref{tab:viewfinder_param} and the parameters for the backbone are provided in Figure \ref{fig:trunk}.
\begin{itemize}
    \item The first of these models is trained to minimize the LeJEPA objective from Equation \ref{eq:lejepa_loss} with $\lambda=0.5$ and $|A|=1024$. We label this model with \texttt{SSL}.
    \item The second is trained to minimize 9 supervised learning objectives defined via the BBR building properties available in our dataset, see Appendix \ref{appendix:datasets} for the building properties we use. We label this model with \texttt{TRANSFER}.
    \item The third model is trained directly to predict the insurance frequency and severity components via a set of log-linear prediction heads. These prediction heads are only used during pretraining and separate GLMs are fitted for the downstream cross-validation experiments based on the intermediate features produced by this method. We label this model with \texttt{ORACLE-DIRECT}.
\end{itemize}

\begin{table}[htbp]
\centering
\begin{tabular}{lccc}
\toprule
Modality & Data size $S_m$ & Patch size $Q_m$ & Total patches $A_m$ \\
\midrule
Obl. photo & $128 \times 128 \times 3$ & $8 \times 8 \times 3$ & 256 \\
Ort. photo & $32 \times 32 \times 3$ & $4 \times 4 \times 3$ & 64 \\
Height difference & $64 \times 64$ & $8 \times 8$ & 64 \\
Bluespot & $64 \times 64$ & $16 \times 16$ & 16 \\
\bottomrule
\end{tabular}
\vspace{5pt}
\caption{Preprocessing parametrization. Data size $S_m$ describes the dimensions of the input modal samples after initial preprocessing. Patch size $Q_m$ describes the shape of the patches that we partition each modal sample into. Total patches $A_m$ is the resulting length of the flattened sequence of patches for each modality. Note that here we have $S_{n,m} = S_m, A_{n,m} = A_m$ for all $n=1,\ldots,N$, since all samples per modality are coerced to identical shapes during preprocessing.}
\label{tab:viewfinder_param}
\end{table}

For convenience, we conduct all pretraining, i.e.\ learning the feature extractor
$\eta$, on the training set of the first
cross-validation split, i.e.\ on the nine folds other than the first validation fold.
The advantage of this was that we were able to obtain rough estimates of performance for the models via the first validation fold. This was used to decide when models were stopped in order to limit the computational requirements for our experiments and for debugging. This choice comes with two severe drawbacks. First and foremost, the \texttt{ORACLE-DIRECT}-model is trained on the insurance frequency and severity, which constitutes a massive case of target leakage as the model is theoretically able to memorize 9 out of 10 folds from the pretraining---hence the \texttt{ORACLE}-label. In practice, we do not observe this. Instead as we will see in Section \ref{sec:experiment_glms}, the \texttt{ORACLE-DIRECT} model performs similar to the other models for severity and worse for frequency. We attribute the lack of blatant overfitting to aggressive augmentation, but note that some overfitting may have occurred anyway, particularly for severity. We remark that a way to obtain statistically valid performance estimates for the \texttt{ORACLE-DIRECT}-model would require a separate model be fitted for each training fold in order to avoid target leakage. Due to limitations on time, compute and the increased complexity of the implementation, we did not pursue this route.

Secondly, while the \texttt{SSL}- and \texttt{TRANSFER}-models do not see the insurance claims during pretraining, they could likely be improved from including the data from all 10 folds instead of only 9 of these. Yet, our results are likely also constrained by the fact that we only consider buildings insured by If P\&C Insurance Ltd., which only covers a fraction of the Danish market. Thus, collecting more publicly available data on buildings that we have not considered here could likely also have improved the models.

For all experiments, we use the augmentation procedure described in Section \ref{sec:methods_augmentation}. Our specific choice of hyperparameters is detailed in Table \ref{tab:subsample_params}. All models were trained with 128-sample mini-batch stochastic gradient descent using the Adam optimizer \citep{kingma_adam_2017}, linear warm-up for 500 optimization steps, gradient accumulation such that gradients were averaged from 5 optimizer steps before being applied to the model weights, and gradient clipping to ensure $||\nabla_\omega L||_2 \leq 1$. Altogether, we trained the \texttt{SSL}/\texttt{TRANSFER}/\texttt{ORACLE-DIRECT} models for 1400k/2000k/700k steps respectively and saved a copy of the model weights every 100,000 steps. Our further analysis considers only models trained for 100,000 steps, 400,000 steps, 700,000 steps, 1,000,000 steps, 1,400,000 steps, or 2,000,000 steps.

\begin{table}[htbp]
\centering
\begin{tabular}{lcc}
\toprule
Modality & $T_m^{\min}$ & $T_m^{\max}$ \\
\midrule Obl. photo & 16 & 64 \\
Ort. photo & 4 & 32 \\
Height difference & 4 & 32 \\
Bluespot & 1 & 8 \\
\midrule 
\midrule
& $L^{\text{min}}$ & $L^{\text{max}}$ \\
Final sequence length $L$ & 16 & 32 \\
\bottomrule
\end{tabular}
\vspace{5pt}
\caption{Augmentation parametrization. This process is repeated $V=4$ times per sample to form 4 augmented views. For each view, we select $T_{n,m} = T_m$ embeddings from the $m$th modality and subsequently choose $L_n = L$ of the total selected embeddings across modalities. That is, we sample the same number of tokens per view, but which tokens sampled will differ between views. Both $T_m$s and $L$ are sampled uniformly at random between the minimum and maximum values. If $\sum T_m \leq L$, we skip the second stage of subsampling, otherwise we use $p_{\text{cohesion}}=0.8$ and independent permutations per view. Specifically for oblique photos, we sample a random direction to use per building, which is shared among all views. The sampled direction may vary if the same sample is encountered multiple times during training.}
\label{tab:subsample_params}
\end{table}

\begin{figure}[htbp]
\centering
\iflatexml
    \includegraphics[width=0.55\linewidth]{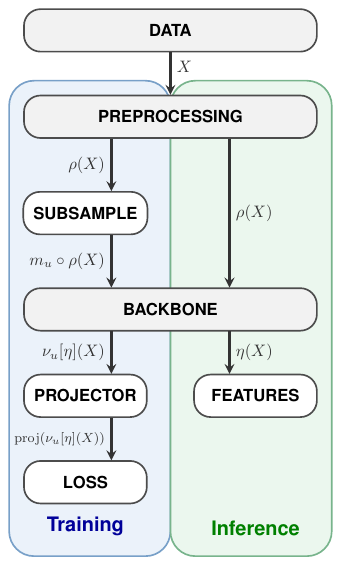}
\else
    \begin{tikzpicture}[scale=0.8, transform shape]
        \input{diagrams/pretraining_vertical}
    \end{tikzpicture}
\fi
\caption{Full training and inference setup. The data is first split into patches, positionally tagged, and projected in the preprocessing step. During training, the patch sets are subsampled in order to produce multiple distinct views of each building. Subsampling is skipped during inference, here the full set of patches is forwarded to the backbone, which processes the patches and compacts the resulting features into a single $384$-dimensional vector per building. During training, the resulting feature vectors are passed through a projector, which further compacts the feature to a $96$-dimensional vector per building. These final representations are the basis for calculation of the LeJEPA loss. The auxiliary objective and insurance objective probes are fitted directly on top of the backbone with no use of a projector.}
\label{fig:training_setup}
\end{figure}

For the self-supervised objective, rather than passing the output of the backbone directly to the objectives we wish to optimize, we follow \citet{bordes_guillotine_2022} and insert a projector between the backbone and the objective. This model is discarded at inference time. The overall structure of the training and inference processes is shown in Figure \ref{fig:training_setup}. Note that for the transfer learning and end-to-end training experiments, no projector is used. The projector we employ is a standard feedforward neural network with GELU \citep{hendrycks_gaussian_2023} activations for non-terminal layers and three layers with $384$, $384$ and $96$ neurons per layer respectively. The final output of the projector is normalized across the feature dimension.

\subsection{Insurance risk models}\label{sec:experiment_glms}
Following the pretraining of our feature extractor(s), we use the obtained feature extraction models to extract features for each building in the portfolio we consider. Based on these features and the traditional building attributes and geospatial attributes, we fit generalized linear models for the frequency and severity of claims. 
Further information on the datasets are given in Appendix \ref{appendix:datasets}.
Specifically, we consider the following feature sets:

\texttt{BLD}: 
The nine BBR building features. These are available for most buildings in Denmark.

\texttt{BLD + ENV}: A feature collection which contains the same features as \texttt{BLD}, but additionally contains the low-dimensional environmental features we have access to. Specifically mean daily precipitation, mean daily temperature, soil saturation, phreatic depth, terrain elevation and HAND index.

\texttt{BLD + ENV + UNSUPERVISED}: A feature collection which contains the same features as \texttt{BLD + ENV}, but additionally contains the $384$-dimensional feature vectors we obtained from a feature extractor. The variations of this model that we consider are:
\begin{itemize}
    \item \texttt{BLD + ENV + SSL\_X} for the feature extractor trained with the self-supervised objective after $X$ steps.
    \item \texttt{BLD + ENV + TRANSFER\_X} for the feature extractor trained with the building attribute transfer learning objective after $X$ steps.
    \item \texttt{BLD + ENV + ORACLE-DIRECT\_X} for the feature extractor trained with the insurance frequency and severity objectives after $X$ steps.
\end{itemize}

All models are fitted with log-links and a mixed $L_1$- and $L_2$-penalty term. The frequency models are Poisson generalized linear models and the severity models are gamma generalized linear models. The implementation is based on the \texttt{glum}-package \citep{_2026_quantco} and the scikit-learn-package \citep{pedregosa_scikit-learn_2011}. In order to select the ratio of $L_1$-penalization and the overall penalty strength, we run internal 3-fold cross-validation on each training fold and pick whichever combination of parameters achieves the best inner cross-validation deviance.

Each model is fitted and scored once per our 10 outer cross-validation folds. For the frequency models, we calculate the Poisson deviance, while for the severity models, we calculate the gamma deviance. In order to compare models, we compute pairwise differences in log-deviance for each testing fold (results are similar for absolute deviance differences, but less easily interpreted). In order to test for whether these differences have a non-zero mean, we calculate the standard errors using the Nadeau-Bengio correction \citep{nadeau_inference_2003} in order to get approximate $95\%$ confidence intervals for the difference in per-fold performance between each pair of models. This correction replaces the usual paired t-test confidence interval $\hat{\mu} \pm q_t(0.975) \hat{\sigma}\sqrt{\frac{1}{k}}$ with $\hat{\mu} \pm q_t(0.975) \hat{\sigma}\sqrt{\frac{1}{k} + \frac{1}{k-1}}$ in order to correct for reuse of training data across the cross-validation scheme. The resulting mean differences and confidence intervals are exponentiated in order to be interpreted as deviance ratios between folds.

\subsubsection{Frequency models}\label{sec:experiment_freq}
\begin{figure}[htbp]
    \centering
    \includegraphics[width=\linewidth]{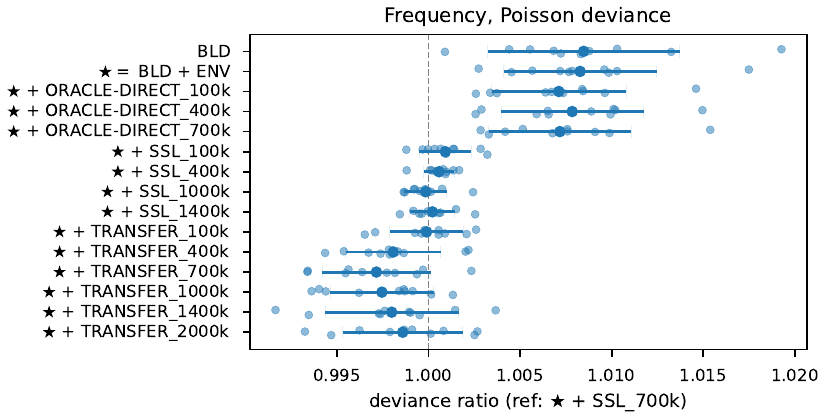}
    \caption{Nadeau-Bengio paired t-test 95\% confidence intervals for the Poisson deviance ratio between models and the \texttt{BLD + ENV + SSL\_700k}-model. Highlighted central estimates correspond to geometric means of deviance ratios across folds.}
    \label{fig:frequency_reference_forest_deviance}
\end{figure}

A detailed breakdown for the results related to the frequency models is shown in Figure \ref{fig:frequency_reference_forest_deviance}.

The first point we wish to highlight from Figure \ref{fig:frequency_reference_forest_deviance} is that the reference model \texttt{BLD + ENV + SSL\_700k} appears to strongly outperform the models using only building and geospatial attributes. This is a clear confirmation of the fact that a suitable pretraining method is able to extract useful features from the sources of unstructured data that we consider. It also outperforms the \texttt{ORACLE-DIRECT}-model, which is similar in performance to the models not using unstructured data even with potential target leakage.

The second point worth highlighting is that the \texttt{TRANSFER}-model seems to perform better in general, although no particular model instance can be concluded to perform better than the reference on a $95\%$ confidence level. We also note that performance seems to degrade after a certain number of training steps with the \texttt{BLD + ENV + TRANSFER\_700k} model doing the best on average.

\begin{figure}[htbp]
    \centering
    \includegraphics[width=\linewidth]{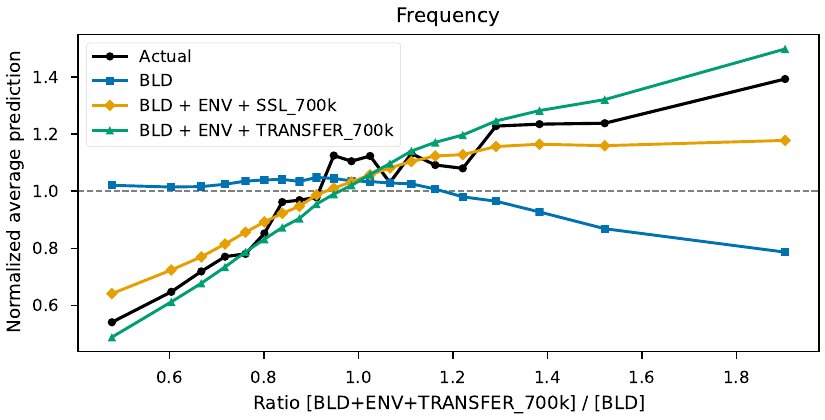}
    \caption{Double-lift chart for the frequency models based on 20 groups of equal exposure. Group average predictions are normalized with respect to the portfolio average frequency.}
    \label{fig:frequency_double_lift}
\end{figure}

We also consider a double-lift chart \citep{goldburd-Generalized-2025} for a few select frequency models. The chart is constructed from out-of-fold predictions by computing, for each observation, the ratio between the predicted frequencies from the \texttt{BLD + ENV + TRANSFER\_700k} model and the \texttt{BLD} model. Observations are then sorted according to this ratio and partitioned into 20 groups of equal exposure. For each group, we compute the exposure-weighted average predicted frequency for each considered model and the observed frequency. Each of these is normalized by dividing the resulting estimates by the portfolio frequency. The resulting double-lift chart is shown in Figure \ref{fig:frequency_double_lift}.

Figure \ref{fig:frequency_double_lift} shows that the \texttt{SSL}- and \texttt{TRANSFER}-models provide substantially greater risk differentiation than the model based solely on building attributes. In particular, the observed frequencies track the predictions of the \texttt{BLD + ENV + SSL\_700k} and \texttt{BLD + ENV + TRANSFER\_700k} models much more closely than those of the \texttt{BLD} model. It does appear that the \texttt{BLD + ENV + TRANSFER\_700k} model underestimates the risk slightly for the low ratios, while it overestimates the risk slightly for the large ratios. However, these differences are minor and the \texttt{BLD + ENV + SSL\_700k} errs by roughly as much in the opposite direction by being too conservative.

\subsubsection{Severity models}\label{sec:experiment_sevr}
\begin{figure}[htbp]
    \centering
    \includegraphics[width=\linewidth]{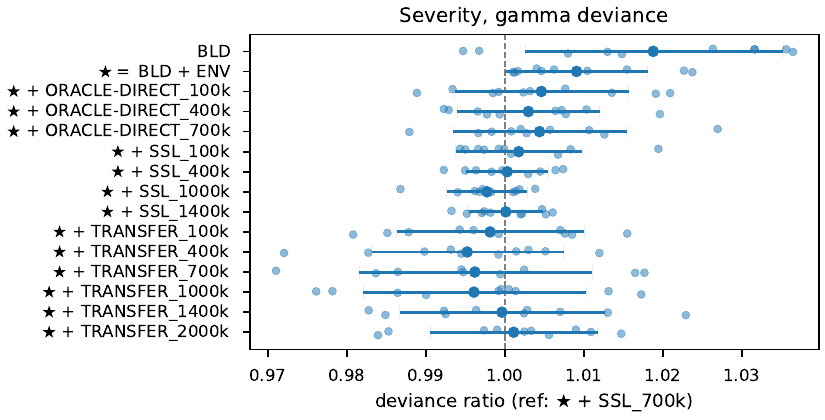}
    \caption{Nadeau-Bengio paired t-test 95\% confidence intervals for the gamma deviance ratio between models using the \texttt{BLD + ENV + SSL\_700k}-model as a reference. Highlighted central estimates correspond to geometric means of deviance ratios over folds.}
    \label{fig:severity_reference_forest_deviance}
\end{figure}

A detailed breakdown for the results related to the severity models is shown in Figure \ref{fig:severity_reference_forest_deviance}.

The first takeaway we wish to highlight from Figure \ref{fig:severity_reference_forest_deviance} is that the \texttt{BLD + ENV + SSL\_700k} reference model making use of the unstructured data seems to be outperforming the \texttt{BLD}- and \texttt{BLD + ENV}-models by a small margin, which is barely significant at the shown $95$\% confidence level. Yet, this means we are fairly confident in concluding that the unstructured data provides additional predictive performance for the severity task, particularly in the case of the best \texttt{TRANSFER}-model.

Secondly, we cannot confidently state that any of the models that do make use of the unstructured data are significantly better or worse than one another. Slight indications point to the \texttt{TRANSFER}-model being favorable as we also saw for frequency, and that the \texttt{ORACLE-DIRECT}-model is slightly unfavorable even with the advantage of target leakage. Yet the large variance in claim sizes and the low number of claims in our dataset make it difficult to know if the observed differences will generalize.

Third, we highlight that while we do not compare these models directly, there seems to be a large jump in performance between the \texttt{BLD}-model and the \texttt{BLD + ENV}-model, which indicates that the tabular geospatial features provide a sizable boost to the predictive performance.

\begin{figure}[htbp]
    \centering
    \includegraphics[width=\linewidth]{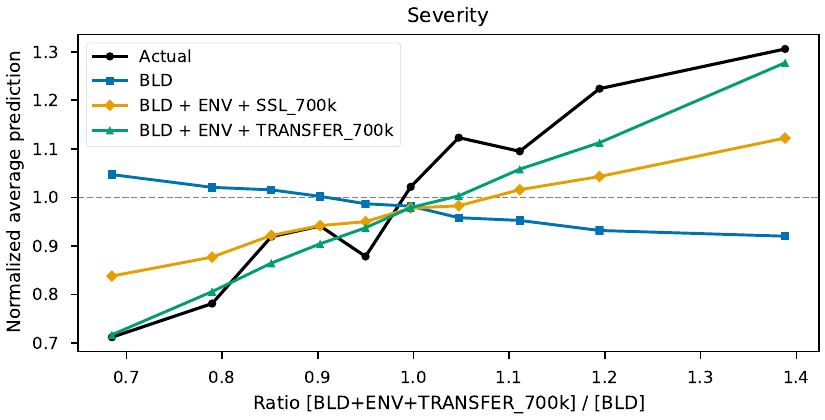}
    \caption{Double-lift chart for the severity models based on 10 groups of equal size (equal number of claims). Group average predictions are normalized with respect to the portfolio average severity.}
    \label{fig:severity_double_lift}
\end{figure}

We also consider a double-lift chart \citep{goldburd-Generalized-2025} for the severity models. The chart is constructed analogously to the double-lift chart for the frequency component except that we use 10 equal size bins instead of 20. The chart is shown in Figure \ref{fig:severity_double_lift}.

What can be observed from Figure \ref{fig:severity_double_lift} is that no model seems to provide fully satisfactory risk discrimination. The lower risks are well captured by the \texttt{BLD + ENV + TRANSFER\_700k} model, but the top risks are underestimated by all models, although the \texttt{TRANSFER}-model does the best job of adequately describing their risk. One possible explanation is that the selected penalization parameters induce excessive shrinkage. Since the internal cross-validation procedure selects these parameters using only the training portion of each fold, stronger regularization may be preferred than would be optimal when fitting on the full dataset.

\section{Discussion and conclusion}\label{sec:discussion}
For this paper, our aim was to demonstrate that using a self-supervised objective for pretraining a feature extractor is a competitive method for obtaining insurance-relevant feature vectors from unstructured data. We outlined our approach to this problem in Section \ref{sec:methods} and demonstrated the method empirically in Section \ref{sec:experiments} together with the obvious alternatives.

As baseline models, we fitted generalized linear models with and without classical geospatial features in the spirit of \citet{heinrich-mertsching_assessing_2023}. For the frequency models, the benefit of these features was small, but for the severity models it was quite substantial. A more detailed investigation into our results (not reported) revealed that the benefit almost exclusively stems from the meteorological features (precipitation and temperature) and not from the orographic or hydrological features.

This was surprising to us, since \citet{heinrich-mertsching_assessing_2023}, who studied a Norwegian dataset, found orography to be an important predictor for insurance risk. However, our results may not contradict previous results. Rather, we believe the results are a consequence of the orographical and hydrological conditions for our study area. Denmark is flat compared to Norway and due to its small size and long coastline, the largest distance from any point in Denmark to the sea is approximately 50 km. Hence, the potential for large scale pluvial flooding is limited. The results thus highlight the care that must be exercised when extrapolating models and results to new study areas.

For both temperature and precipitation, we used averages computed from 10 km grid cells over the 2014--2017 period. While these averages seem to improve risk estimates, we acknowledge that the used period is much shorter than reference periods typically used in meteorological science, and hence we conjecture that predictions could be improved by using a more accurate climatic reference for daily precipitation and temperature. However, we also cannot discount the possibility that the meteorological features act as a spatial proxy, in which case little more would be gained from more accurate meteorological assessments.

Across both frequency and severity models, we observed that extracting features from our available sources of unstructured data using a feature extractor trained on either a self-supervised objective or a set of auxiliary tasks yielded notable increases in predictive performance. Our results indicate that the feature sets obtained through transfer learning reduce the insurance risk model deviance a bit more on average compared with the feature sets obtained through self-supervised pretraining. However, the results also seem to be a bit more variable across folds and with a potential for overfitting to the transfer tasks.

It is perhaps not surprising that in the presence of additional relevant information in the form of auxiliary labels, we can obtain a more adequate feature extractor. However, we still believe that basing a feature extractor on a purely self-supervised loss is valuable, because it covers cases where there are no obvious auxiliary tasks available for transfer learning. We did not explore hybrid methods using both auxiliary tasks and self-supervised learning, but such methods could be an interesting direction for future research.

Our work aligns at large with the contribution of \citet{blier-wong_representation-learning_2024}. We did however introduce the necessary architectural improvements to the shared framework which turn it into a practical off-the-shelf method for obtaining low-dimensional feature vectors from combinations of unstructured modalities rather than just images. While the framework can be applied with limited domain-specific modifications, performance remains dependent on choices such as the architecture, pretraining objective, and training procedure, whose influence warrants further investigation. Note also that we did not require a pretrained model to obtain promising results in our setting. We leave it as further work to explore the impact of using a pretrained model rather than pretraining from scratch.

While the learned representations consistently improved predictive performance, our methodology does not directly reveal which characteristics of the underlying data are encoded in the extracted features. Understanding the information captured by these representations and developing methods for interpreting their contribution to risk estimation also remains an important direction for future work.

We also note that our results provide some empirical evidence suggesting that directly training on insurance data alone is a challenging and often ineffective strategy for extracting features from unstructured data. Even in the presence of target leakage, our feature extractor trained on insurance data failed to perform better than the alternatives. We therefore cannot recommend this strategy when stronger alternatives are available.

\section*{Acknowledgements}
We gratefully acknowledge the support of several colleagues at If P\&C Insurance Ltd. In particular, Camilla Schaldemose Krog for methodological discussions and feedback on the practical insurance application, Katrine Hjorth for assistance with procurement and expertise regarding the insurance data, Vladimir Tripkovic for support with procurement and management of geospatial data, and Kristoffer Linder-Steinlein for various helpful comments and suggestions on methodology. We also gratefully acknowledge the support of If P\&C Insurance Ltd.\ for providing insurance data to the project.

\section*{Financial Support}
This project was conducted in relation to the Industrial PhD program for R.V. Munkner, which is sponsored jointly by If P\&C Insurance Ltd.\ and the Danish Innovation Fund. T.L. Thorarinsdottir acknowledges the support of the Research Council of Norway through grant number 332645 (Integreat).

\section*{Competing Interests}
R.V. Munkner, T.S. Vaarby, and K.S. Jacobsen are employed by If P\&C Insurance Ltd., which co-funds R.V. Munkner's Industrial PhD and provided the insurance dataset used in this study. The remaining authors declare no competing interests.

\section*{Data Availability}
All geospatial, meteorological, and building-registry datasets used in this study are publicly accessible from the Danish data providers linked in Appendix~\ref{appendix:datasets}. The insurance portfolio and claims records are proprietary to If P\&C Insurance Ltd.\ and cannot be made publicly available due to commercial and privacy restrictions.

{\small
\setlength{\bibsep}{1.5pt plus 0.5pt}
\bibliographystyle{preamble/styles/astin}
\bibliography{references}
}

\newpage
\appendix
\section{Datasets}\label{appendix:datasets}
This appendix describes the datasets used for our experiments in additional detail. All data, except those relating to insurance claims filed by the policyholders at If P\&C Insurance Ltd., were obtained from the corresponding Danish data providers free-of-cost. See each dataset section for a reference to the corresponding provider.

Since our goal is to obtain models that are predictive for future risk of insurance-relevant water-related claims, it is important that we avoid temporal leakage. We consider insurance records within the period 2018--2024 and consequently, we only allow ourselves to consider meteorological data and aerial imagery data collected up to 2017. Due to availability of data, we could not enforce the same strict constraints on building and geographic data, i.e.\ building attributes, digital elevation models and derived hydrological indices. We acknowledge that this is a potential weakness of our study, but argue that these sources of data are largely static and thus the risk of temporal leakage is limited.

\subsection{BBR - Danish Registry of Buildings}
\textbf{Additional information}: \url{https://bbr.dk/forside}.

The Danish Registry of Buildings (Bygnings- og Boligregistret, BBR) holds various tabular features relating to Danish buildings. The main purpose of the register is to provide an informed basis for regulatory decisions, and hence most of the features contained in the register are not relevant for the physical characteristics of each building. We focus on the characteristics which are presumed to have a direct or indirect association with the risk of water-related damage and describe these characteristics in the sections below.

\subsubsection{Building type}
\begin{figure}[htbp]
    \centering
    \includegraphics[width=0.88\linewidth]{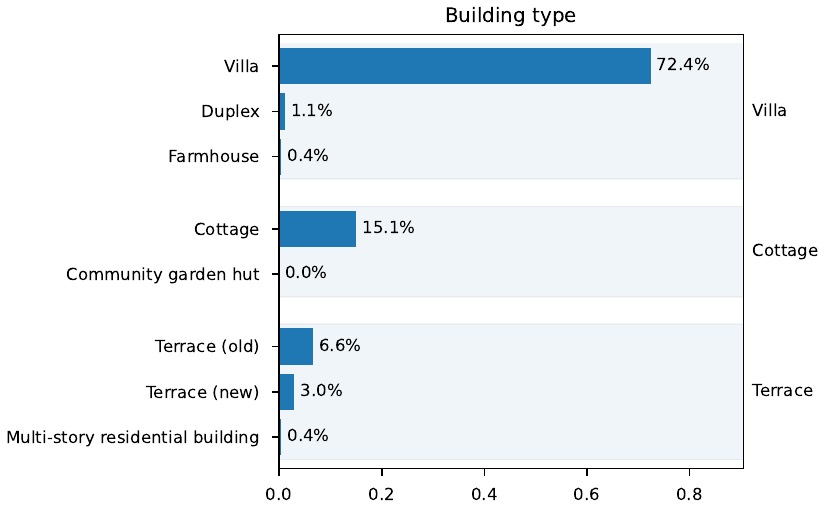}
    \caption{Marginal distribution of building types across BBR data.}
    \label{fig:building_type}
\end{figure}

Buildings are classified by their type of usage. The usage code system includes a broad variety of building types, which also include non-housing buildings which are outside the scope of our analysis. Therefore, we focus on a few select building classes, which constitute the majority of the insured buildings dataset. Some of the classes that we consider still have few observations and therefore we group them with semantically similar properties into either of \texttt{Villa}, \texttt{Cottage}, or \texttt{Terrace} (terraced housing), see Figure \ref{fig:building_type} for a detailed view of the grouping.

\subsubsection{Construction year}
\begin{figure}[htbp]
    \centering
    \includegraphics[width=0.88\linewidth]{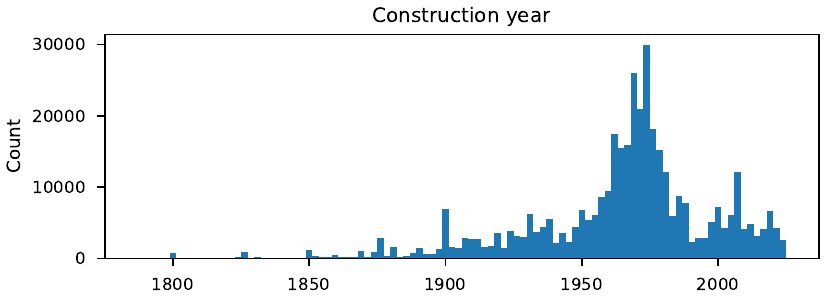}
    \caption{Marginal distribution of the construction year across BBR data. The plot is truncated at the 0.5\% quantile of the construction year for a cleaner visualization.}
    \label{fig:construction_year}
\end{figure}

The construction year of each building is recorded in the BBR. We chose to discretize this feature into ten bins of equal size, i.e.\ based on the empirical quantiles, since a linear relationship between building age and insurance risk can generally not be assumed. See Figure \ref{fig:construction_year} for the marginal distribution.

\subsubsection{Building footprint area}
\begin{figure}[htbp]
    \centering
    \includegraphics[width=0.88\linewidth]{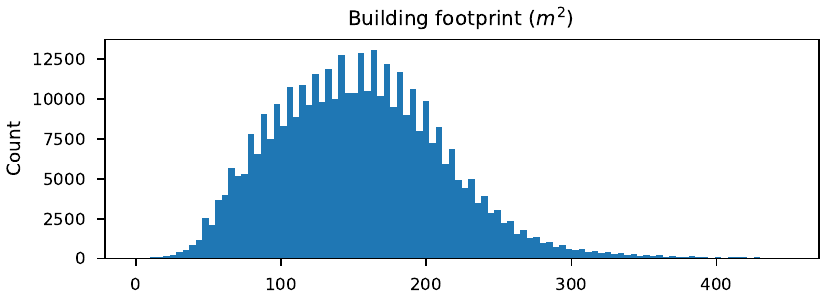}
    \caption{Marginal distribution of the building area across BBR data. The plot is capped at the 99.5\%-quantile of the building area for a cleaner visualization.}
    \label{fig:built_area}
\end{figure}

The size of each building footprint area is included in the BBR. This variable is right-skewed and we deem it advantageous to bin the values into ten distinct bins based on the quantiles of the empirical distribution. See Figure \ref{fig:built_area} for the marginal distribution.

\subsubsection{Wall material}
\begin{figure}[htbp]
    \centering
    \includegraphics[width=0.88\linewidth]{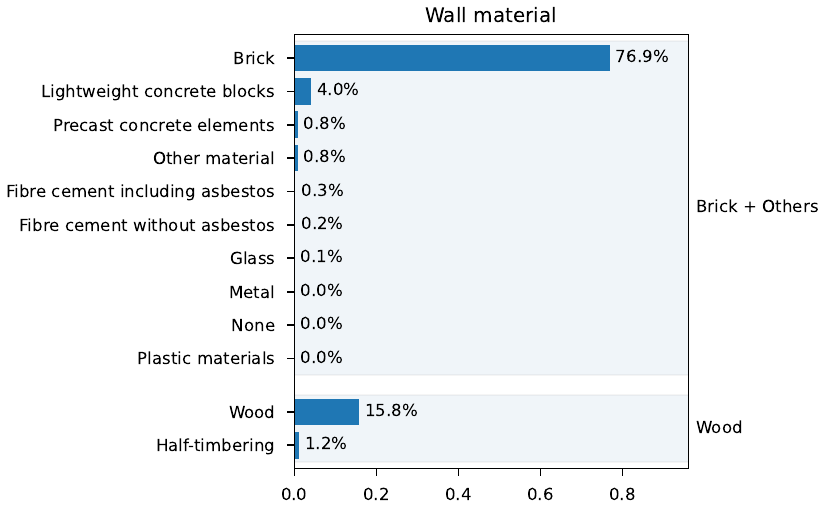}
    \caption{Marginal distribution of wall material across BBR data.}
    \label{fig:wall_material}
\end{figure}

Each building in the BBR is associated with a single wall material class. The observed values for our dataset are mainly \texttt{brick} (77\%) and \texttt{wood} (16\%), see also Figure \ref{fig:wall_material}. We thus focus on estimating the difference between these two categories and therefore merge most of the low-cardinality levels with \texttt{brick}, since \texttt{brick} is the majority class and it is infeasible to estimate a reasonable effect from the low-cardinality classes. The only exception is \texttt{half-timbered}, which is a wood-based construction form and hence merged with the \texttt{wood} class.

\subsubsection{Roof material}
\begin{figure}[htbp]
    \centering
    \includegraphics[width=0.88\linewidth]{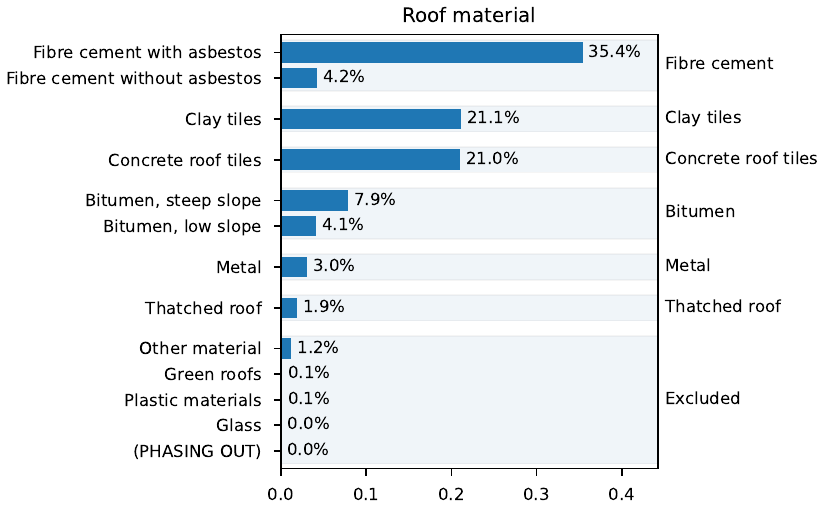}
    \caption{Marginal distribution of roof materials across BBR data.}
    \label{fig:roof_material}
\end{figure}

The building roof type is classified into one of several classes, but some of these naturally correspond to groups, i.e.\ bitumen roofing with different slopes and fiber cement roofs with and without asbestos. We consider these equivalent, but otherwise split out the remaining categories into distinct factor levels, see also Figure \ref{fig:roof_material}. A few low-prevalence categories are excluded from the dataset, since there is no clear majority class and we believe that dropping these buildings entirely is less damaging to the analysis than merging them with another class.

\subsubsection{Basement presence}
\begin{figure}[htbp]
    \centering
    \includegraphics[width=0.88\linewidth]{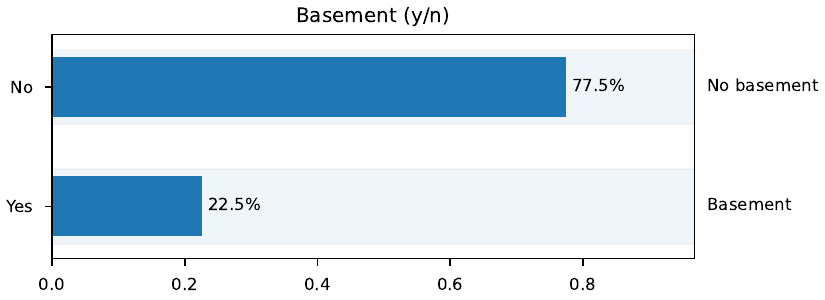}
    \caption{Marginal distribution of basement presence across BBR data.}
    \label{fig:basement}
\end{figure}

If a building in the BBR has a basement, the area of that basement is included in the BBR. For our dataset, most buildings do not have a basement, and the basement areas for those buildings that have a basement are strongly right-skewed. We therefore conclude that the most reasonable use of the basement area feature is to use it as an indicator of basement presence. The resulting distribution of the basement presence is shown in Figure \ref{fig:basement}.

\subsubsection{Bathroom count}
\begin{figure}[htbp]
    \centering
    \includegraphics[width=0.88\linewidth]{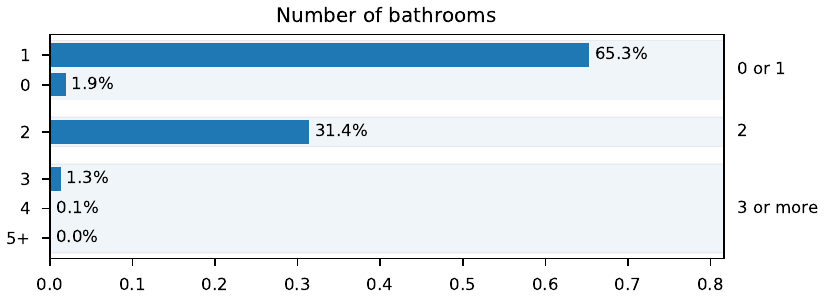}
    \caption{Marginal distribution of the number of bathrooms per house across BBR data.}
    \label{fig:bathrooms}
\end{figure}

The number of bathrooms within each building is also listed in the BBR. Most buildings have either one or two bathrooms. In order to encode this information in a natural way, we group this variable in three groups with the first corresponding to zero or one bathroom, the second corresponding to two bathrooms and the third corresponding to three or more bathrooms. See also Figure \ref{fig:bathrooms}.

\subsubsection{Residential zone}
\begin{figure}[htbp]
    \centering
    \includegraphics[width=0.88\linewidth]{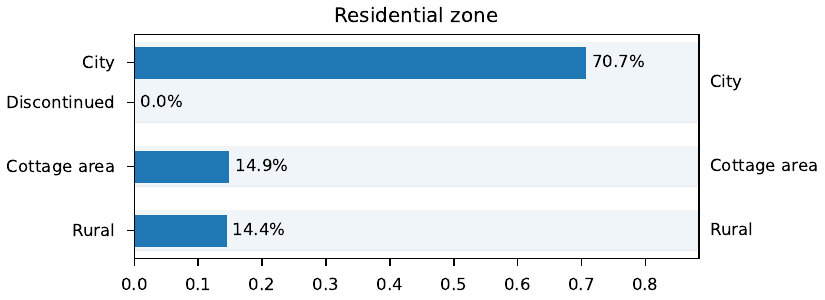}
    \caption{Marginal distribution of residential zone across BBR data.}
    \label{fig:residential_zone}
\end{figure}

The residential zone describes where each building is located. Most buildings are located in some form of city or town, while the remaining are either located in a cottage area or in a rural area. Very few buildings have a \texttt{Discontinued} code, which we simply group with \texttt{City}, since there are so few and these are likely erroneous markings. See Figure \ref{fig:residential_zone} for the resulting marginal distribution.

\subsubsection{Purchase price}
\begin{figure}[htbp]
    \centering
    \includegraphics[width=0.88\linewidth]{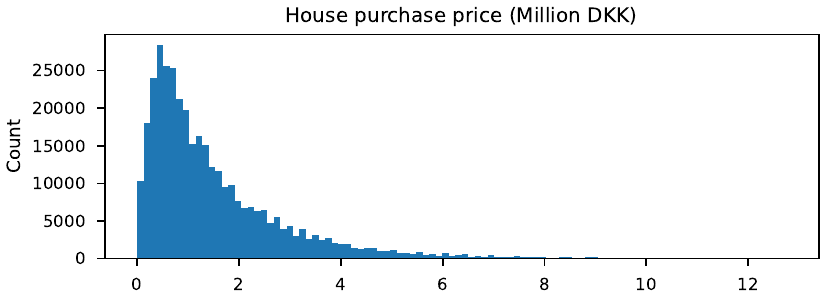}
    \caption{Marginal distribution of the purchase price per house across BBR data in million DKK. Note that values above the $99.5\%$ quantile are removed from the plot. Additionally, properties with missing purchase prices are not shown.}
    \label{fig:purchase_price}
\end{figure}

The purchase price (without adjustment for inflation) is included in the BBR. In a moderate number of cases, the prices are missing, and otherwise the prices are right-skewed, see Figure \ref{fig:purchase_price}. We binned the values based on the observed quantiles into ten equally sized groups and added an eleventh group for buildings with missing prices.

\subsection{DMI - Danish Meteorological Institute}
\textbf{Additional information}: \url{https://www.dmi.dk/friedata/dokumentation-paa-engelsk}.

\begin{figure}[htbp]
    \centering
    \includegraphics[width=0.85\linewidth]{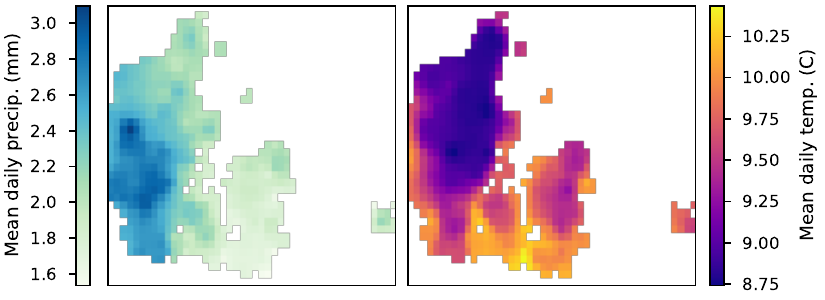}
    \caption{Mean daily precipitation (mm) and temperature ($^\circ\text{C}$) for Denmark over the period 2014--2017 (both inclusive).}
    \label{fig:dmi}
\end{figure}

The Danish Meteorological Institute (DMI) provides weather forecasts and historical weather data for Denmark. All data is provided as time series at grid scales of either 10 km or 20 km ground sampling distance (GSD). These values are interpolated from the raw time series obtained at the DMI's measuring stations. Since we want to know how local weather characteristics affect insurance risk, we use the 10 km GSD dataset. While the institute provides a series of different measurements, we focus on precipitation and temperature, since these are assumed to be the most relevant and follow \citet{heinrich-mertsching_assessing_2023}. To avoid temporal leakage, we only use the average historical measurements during the period 2014--2017. The resulting feature maps are shown in Figure \ref{fig:dmi}.

Note that since we only average over 4 years of weather data, the maps we obtain are not necessarily representative of long-term weather conditions in Denmark. Ideally, we would have access to similar data for a thirty-year historical period in order to establish a suitably representative set of maps, yet this is not available from the data we obtain from DMI. In order to connect the meteorological features to individual buildings, we assign each building with the value of the corresponding grid cell of the building centroid. This is assumed to be reasonable, since the meteorological features are slowly varying in space and have a very coarse resolution.

\subsection{DHM - Danish Height Model}
\textbf{Additional information}: \url{https://dataforsyningen.dk/data/928}.

Each year, the Danish Agency for Climate Data collects LiDAR scans of one out of five parts of the country, thus collecting data for the entirety of Denmark over a five-year cycle. These scans are used to continuously update digital terrain height and surface height models (Digital Elevation Models, DEMs). The difference between terrain and surface models is that the terrain model is processed by removing all points from the LiDAR scans that contain buildings, trees or other surface features.

The resolution of the resulting DEMs is 0.4 m GSD, hence individual houses and terrain features can accurately be discerned from the DEMs. We use this data in multiple ways. First, the elevation of a building above sea level may be indicative of the hydrological conditions for that building and thus affect the insured risk. In order to account for this, we sample the terrain DEM close to each house of interest and directly use this in our models for insurance risk.

\begin{figure}[htbp]
    \centering
    \includegraphics[width=0.85\linewidth]{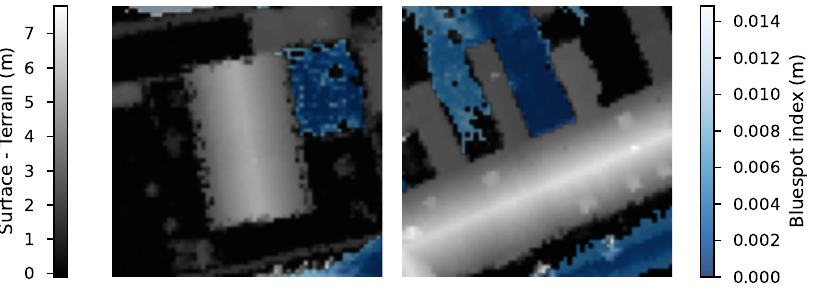}
    \caption{Example of the \texttt{Surface} - \texttt{Terrain} height difference around two buildings. The bluespots surrounding the buildings are drawn on top, clearly showing where water would be expected to flow during heavy rain.}
    \label{fig:bluespot}
\end{figure}

Second, the fine surface details may contain information relevant to the insurance risk, i.e.\ the shape of the roof or the presence of nearby trees. In order to account for such local features, we consider a difference between the DEMs, i.e.\ $\texttt{Diff} = \texttt{Surface} - \texttt{Terrain}$. Computing this difference in an area around each house leads to one-channel images, which are not suitable for direct modeling in risk models, but which may be provided as input for our self-supervised feature extraction method. Note that computing the difference between terrain and surface heights also removes the regional signal, thus forcing the self-supervised model not to rely on this shortcut signal for identifying different views of the same building. For an example of how these height difference maps would look, see Figure \ref{fig:bluespot}. For our experiments, we clip the observed elevation differences to $[0\text{ m}, 10\text{ m}]$ and scale the clipped differences to $[0,1]$.

\subsection{Bluespot and HAND}
\textbf{Additional information (bluespot)}: \url{https://dataforsyningen.dk/data/2698}.

Based on a digital elevation model, e.g.\ DHM terrain or surface, it is possible to derive a wealth of hydrological indices. In this work, we consider two such indices, namely Bluespot and HAND.

Bluespot assumes that each cell of the underlying DEM is impermeable and simulates a uniform rainfall event across Denmark. Based on the standard D8 routing algorithm \citep{ocallaghan_extraction_1984}, water is routed to lower elevation cells, where it pools until the cell is full. For each simulated rain amount, this leads to a binary map describing which cells are flooded. The bluespot index for each cell is then calculated as the smallest amount of precipitation (measured in meters) it takes to flood that particular cell. Bluespot is calculated by the Danish Agency for Climate Data based on the DHM surface model including a number of hydrological corrections (e.g.\ underflow at bridges) and published at 0.4 m GSD.

Due to the high spatial resolution of the Bluespot index, we decided to include it with our feature extractor. For our experiments, we truncate the observed values to $[0\text{ m}, 4\text{ m}]$ and replace missing values (i.e.\ cells that are never flooded) with the upper endpoint of the truncation range. Subsequently, we scale the values to the unit interval.

Height-above-nearest-drainage index was introduced by \citet{nobre_height_2011}. Similar to bluespot, it relies on calculating a D8-routing for each DEM cell. Based on this routing, one can calculate the upstream area of each cell, i.e.\ the number of other cells that drain into the cell up to a proportionality constant. Based on this, one chooses a drainage threshold. Any cell with an upstream area larger than or equal to this threshold is designated as a drainage cell. Since each cell drains into exactly one drainage cell, it is thus possible to calculate the height difference between each cell and the first drainage cell encountered when following the flow downstream. This height difference is then exactly the HAND index.

\begin{figure}[htbp]
    \centering
    \includegraphics[width=0.85\linewidth]{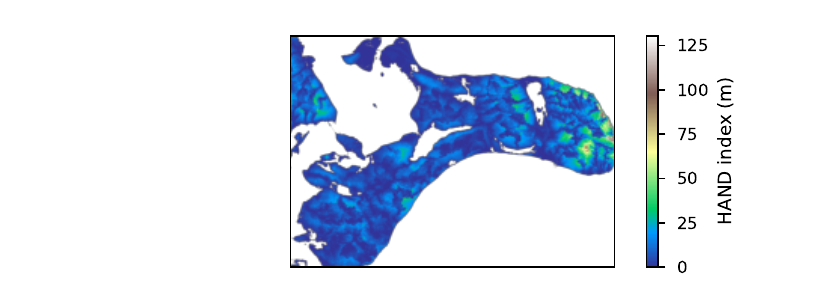}
    \caption{HAND index calculated for the Danish island M\o n (218 km$^2$).}
    \label{fig:hand}
\end{figure}

We computed the HAND index based on DHM terrain, which we resampled to 10 m GSD in order to reduce the computational requirements and to stay consistent with \citet{heinrich-mertsching_assessing_2023}. We set all cells with an upstream area larger than or equal to 0.4 km$^2$ as drainage cells. The computation was performed using the \texttt{pyflwdir} package \citep{noauthor_deltarespyflwdir_2026}. Due to the coarser resolution of the HAND index, we decided not to use it with the feature extractor, but rather only for the downstream insurance risk models. To do so, we sample the HAND value for the grid cell corresponding to each building centroid. An example of the resulting HAND map is shown in Figure \ref{fig:hand}.

\subsection{Soil saturation and phreatic depth - HIP}
\textbf{Additional information:} \url{https://hipdata.dk/}.

\begin{figure}[htbp]
    \centering
    \includegraphics[width=0.85\linewidth]{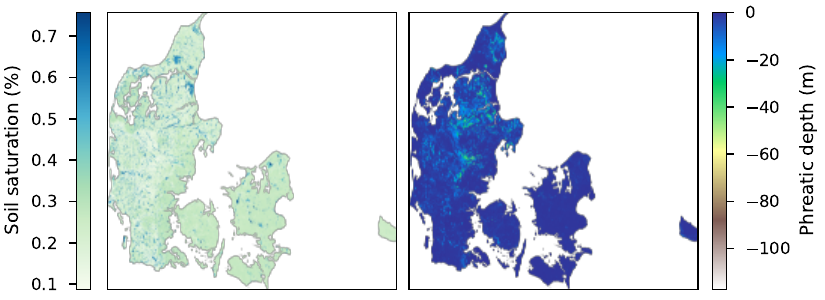}
    \caption{Climatological reference soil saturation and phreatic depth at 100 m GSD for Denmark.}
    \label{fig:hip}
\end{figure}

Based on the national hydrological model for Denmark \citep{stisen-National-2020}, the Danish Agency for Climate Data produces a number of hydrological indices under the model brand \textbf{H}ydrological \textbf{I}nformation and \textbf{P}rognosis System (HIP) \citep{henriksen-Udvikling-2020}. The Danish national hydrological model is a physical model, which simulates the hydrological cycle based on a fine three-dimensional grid covering both surface- and subsurface conditions for Denmark. HIP exposes a number of hydrological indices based on these calculations, of which we have decided to consider the \texttt{soil saturation} and \texttt{phreatic depth}. While the HIP data products offer data at a more granular temporal scale, we have decided to use the climatological averages for each of the above variables over the reference period 1990--2019. Both variables are gridded at 100 m GSD. In order to make this data available for insurance risk modeling, we associate each building with the corresponding cell values for the hydrological variables. See Figure \ref{fig:hip} for a map of these features across Denmark.

\subsection{Orthographic photography}
\textbf{Additional information}: \url{https://dataforsyningen.dk/data/981}.

\begin{figure}[htbp]
    \centering
    \includegraphics[width=0.80\linewidth]{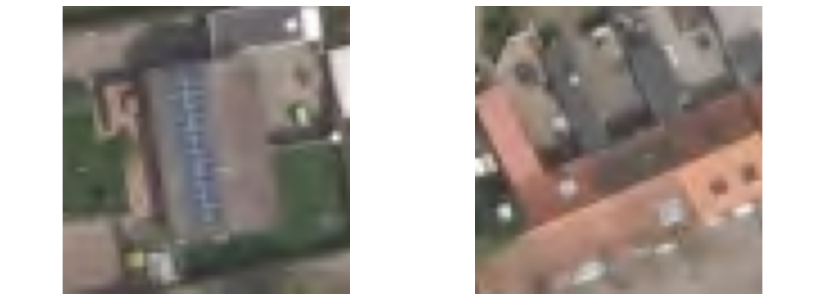}
    \caption{Two orthographic photos corresponding to random buildings from our dataset.}
    \label{fig:orthographic_photo}
\end{figure}

Orthographic photos are photos taken from a plane with a position-aware camera. This allows subsequent georeferencing of the images, thus enabling precise correspondence between projected coordinates and specific image regions. These images are acquired annually each spring and cover all of Denmark. See Figure \ref{fig:orthographic_photo} for an example of two photos from this dataset.

For our analysis, we limit the scope of imagery considered to the 2017-collection of images and we leave out the NIR-channel (near-infrared). The imagery is taken with a varying GSD across the country, but we resample it to 40 cm GSD in order to be consistent with the DEM datasets we use, which also vastly reduces the storage space required for the orthographic photo dataset. For our experiments, we scale the pixel intensities to the unit interval before they are handed to the feature extractor.

\subsection{Oblique photography}
\textbf{Additional information}: \url{https://dataforsyningen.dk/data/1036}.

\begin{figure}[htbp]
    \centering
    \includegraphics[width=0.80\linewidth]{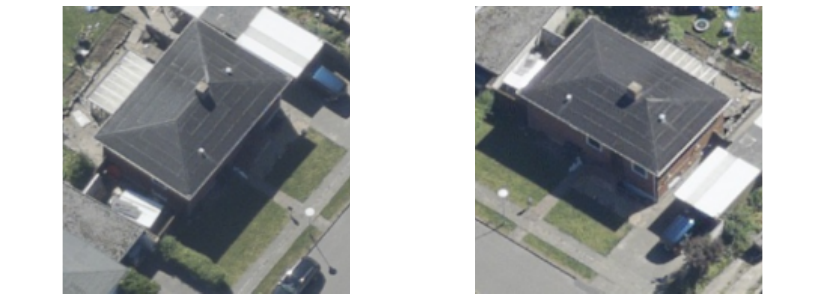}
    \caption{Two oblique photos corresponding to a single building from our dataset.}
    \label{fig:oblique}
\end{figure}

Oblique photos are, similar to the orthographic photos, taken from a plane. However, the difference is that the cameras are no longer pointed directly at the ground, but rather at some oblique angle towards the horizon. This means that images capture building facades and that different sides of each building are visible from different angles. Specifically, each image taken is associated with one of the five viewing directions: east, west, north, south, or nadir, where nadir is taken at the same angle as the orthographic photos. The collection of these pictures is conducted by the Danish Agency for Climate Data, and data has been published for 2017, 2019, 2021 and 2023 at the time we conducted our experiments for this paper. Note that we only use the 2017-collection of oblique photos in order to avoid temporal leakage. See Figure \ref{fig:oblique} for an example of two oblique photos showing the same building.

For our experiments, we randomly sample a new photo direction each time a particular building is encountered during the training procedure. Images are based on a 5-meter buffer around each building's geometry polygon and subsequently scaled and center-cropped (for non-square images) to the target resolution. Finally, the pixel intensities are scaled to the unit interval before the image is handed to the feature extractor.

\end{document}